\pdfoutput=1
\documentclass[aps,prl,twocolumn,superscriptaddress,longbibliography,floatfix]{revtex4-2}

\usepackage{amsmath,amssymb,amsthm,bm}
\usepackage{graphicx}
\usepackage{booktabs}
\usepackage{xcolor}
\usepackage[colorlinks=true,citecolor=blue,linkcolor=blue,urlcolor=blue]{hyperref}

\newcommand{\ket}[1]{|#1\rangle}
\newcommand{\bra}[1]{\langle #1|}
\newcommand{\braket}[2]{\langle #1|#2\rangle}
\newcommand{\Tr}{\mathrm{Tr}}
\newcommand{\RMPO}{\mathcal{R}_{\mathrm{MPO}}}
\newcommand{\Rloc}{\mathcal{R}_{\mathrm{loc}}}
\newcommand{\Rdiag}{\mathcal{R}_{\mathrm{diag}}}
\newcommand{\Rint}{\mathcal{R}_{\mathrm{int}}}
\newcommand{\Heff}{\hat{H}_{\mathrm{eff}}}

\begin{document}
\clubpenalty=10000
\widowpenalty=10000

\title{Area-Law Embedding of Volume-Law Chaos in an Ergodic Sea}

\author{Peng-Fei Zhou}
\affiliation{Center for Quantum Physics and Intelligent Sciences, Department of Physics, Capital Normal University, Beijing 100048, China}

\author{Shi-Ju Ran}
\email[Corresponding author: ]{sjran@cnu.edu.cn}
\affiliation{Center for Quantum Physics and Intelligent Sciences, Department of Physics, Capital Normal University, Beijing 100048, China}

\date{\today}

\begin{abstract}
Exponentially large chaotic subspaces inside an ergodic sea evade single-state tensor networks and global spectral probes. We show that embedding complexity decouples from eigenstate entanglement: shallow-circuit partial isometries and effective Hamiltonians remain area-law for volume-law eigenstates. On a spin ladder ($N\le 80$; local dynamics $N\le 20$) and $\mathbb{Z}_2$ lattice gauge theory ($N\le 31$), compression predicts un-postselected local observables and restricted equilibrium past eigenstate melting and resolves hidden crossovers and spatial doorways without diagonalization.
\end{abstract}

\maketitle

While generic isolated quantum systems obey the eigenstate thermalization hypothesis (ETH)~\cite{Rigol2008Nature}, dynamical constraints can shelter non-thermal subspaces inside a dense mid-spectrum continuum~\cite{Chandran2023ARCMP,Serbyn2021NatPhys,Shiraishi2017PRL,Turner2018NatPhys}, as recently observed across 2D optical lattices, Rydberg arrays, and superconducting processors~\cite{Adler2024Nature,Zhao2025PRX,Wang2025PRXQuantum,Kohlert2023PRL,Zhang2023NatPhys,Bernien2017Nature,Bluvstein2021Science}. Recent theory has sharpened this landscape: individual exact scars can carry volume-law entanglement~\cite{Langlett2022PRB,Ivanov2025PRL,Mukherjee2026PRL}, non-exact states with vanishing energy variance sustain slow asymptotic dynamics~\cite{Gotta2023PRL}, and gapped low-energy prethermalization relies on local rather than global robustness~\cite{Yin2023PRL}. Yet constrained models generically host an \emph{exponentially large} ($2^K$-dimensional) sector at mid-spectrum ($E=0$, with no global many-body gap) that is itself internally chaotic---such as Krylov-restricted thermalizing fragments~\cite{Zhao2025PRX,Sala2020PRX,Moudgalya2022PRX,Moudgalya2021Krylov,Yang2020PRL,Khemani2020PRB,Rakovszky2020PRB,Moudgalya2022RPP}---or undergoes an internal localization crossover~\cite{Herviou2021PRB,Lian2023PRB}. For $K=N/2$, typical eigenstates of this Krylov-ETH manifold follow a detached \emph{half-Page} volume-law branch, $S\approx S_{\mathrm{Page}}(K)\approx \frac{1}{2}S_{\mathrm{Page}}(N)$, suspended beneath the full-Page thermal sea~\cite{Page1993PRL}.

\begin{figure*}[t]
  \centering
  \includegraphics[width=7.0in]{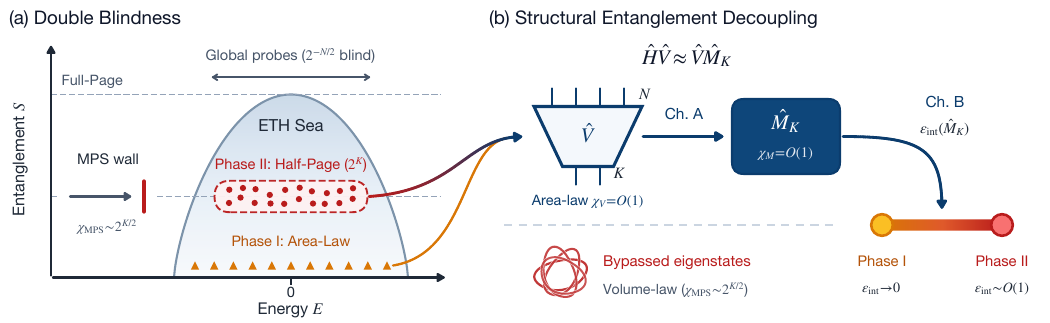}
  \caption{Structural entanglement decoupling. (a) Double blindness: inside the full-Page ETH sea ($N$ qubits), an embedded $2^K$-dimensional sector ($K=N/2$) forms an area-law island (Phase~I) or a half-Page branch (Phase~II), blocking single-state MPS ($\chi_{\mathrm{MPS}}\sim 2^{K/2}$) while staying measure-zero ($2^{-N/2}$) to global probes. (b) Channel~A extracts area-law $(\hat{V},\hat{M}_K)$ [$\chi_V,\chi_M=O(1)$] gauge-invariantly across internal volume-law states; Channel~B probes $\epsilon_{\mathrm{int}}(\hat{M}_K)$ ED-free.}
  \label{fig:schematic}
\end{figure*}

Such a volume-law manifold inflicts a sharp \emph{double blindness} [Fig.~\ref{fig:schematic}(a)]. Even when specialized mid-spectrum matrix-product-state (MPS) solvers reach $N=80$ for isolated area-law scars~\cite{Zhang2023PRL,Ho2019PRL,Khemani2016PRL,Yu2017PRL,Millar2026PRR,Carolan2026PRA}, targeting individual half-Page eigenstates hits an exponential bond-dimension wall ($\chi_{\mathrm{MPS}}\sim 2^{K/2}$). Conversely, global spectral probes and full-spectrum tensor-network diagonalizers~\cite{Pollmann2016PRB,Wahl2017PRX,Zhou2025TNVD} miss a measure-zero ($2^{-N/2}\to 0$) sector. Worse still, exact algebraic fragments~\cite{Matsui2026arXiv,Moudgalya2023PRB,Shiraishi2017PRL} dissolve under generic perturbations $\lambda$: resonant crossings melt exact eigenstates at $\lambda_{\mathrm{ETH}}(N)\to 0$~\cite{Choi2019PRL,Lin2020PRR}, leaving realistic prethermal manifolds~\cite{Han2026PRB,Stephen2024PRL,Ghosh2023PRL,Abanin2017CMP} inaccessible past exact diagonalization (ED).

Here we resolve this deadlock via a structural decoupling principle [Fig.~\ref{fig:schematic}(b)]: \emph{the entanglement of embedding a subspace is independent of the entanglement of its internal eigenstates.} Because the projector $\hat{P}=\hat{V}\hat{V}^\dagger$ is gauge-invariant under arbitrary intra-subspace scrambling, isolating a locally encoded manifold requires only quasi-local dressing across locally off-resonant $O(1)$ excitation gaps---never resolving the $O(2^{-N})$ continuum spacings that break global Schrieffer--Wolff (SW) expansions. Across a two-body spin ladder (certified to $N=80$) and a non-factorizable $1\mathrm{D}$ $\mathbb{Z}_2$ lattice gauge theory ($N\le 31$)~\cite{Homeier2026PRB,Halimeh2021PRXQuantum,Brenes2018PRL}, we show that area-law compression predicts un-postselected local observables and restricted equilibrium past both eigenstate melting and global fidelity collapse (to $N=20$), separates internal chaos from external escape scales, and resolves hidden crossovers ($N\le 50$) and spatial breakdown doorways ($N=31$) completely without diagonalization.

\textit{Isometry-MPO decoupling and scaling to $N=80$.}---We parameterize the embedding of a $2^K$-dimensional sector into an $N$-qubit chain as a shallow $3$-qubit brickwall circuit acting on a local encoding, $\hat{V}=\hat{U}_D\hat{V}_0:\mathbb{C}^{2^K}\to\mathbb{C}^{2^N}$ ($\hat{V}^\dagger\hat{V}=\hat{I}_{2^K}$), and approximate the projected Hamiltonian $\Heff=\hat{V}^\dagger\hat{H}\hat{V}$ by a Hermitian $K$-qubit matrix-product operator (MPO) $\hat{M}_K$. Writing $\hat{Q}=\hat{I}-\hat{P}$, Frobenius orthogonality yields an \emph{exact Pythagorean decomposition} (generalizing slow-operator norms~\cite{Pancotti2018PRB} and variational SW decoupling~\cite{Wurtz2020PRB_VSW} to $2^K$-dimensional isometric manifolds):
\begin{align}
  \RMPO(\hat{V},\hat{M}_K) &\equiv \frac{1}{2^K}\!\left\|\hat{H}\hat{V}-\hat{V}\hat{M}_K\right\|_F^2 \nonumber\\
  &= \underbrace{\frac{1}{2^K}\Tr[\hat{P}\hat{H}\hat{Q}\hat{H}]}_{\Gamma^2(\hat{P})}
  + \underbrace{\frac{1}{2^K}\!\left\|\Heff-\hat{M}_K\right\|_F^2}_{\Rloc}.
  \label{eq:mpo_pythagorean}
\end{align}
Crucially, Eq.~\eqref{eq:mpo_pythagorean} is invariant under any intra-subspace unitary $\hat{V}\mapsto\hat{V}\hat{U}_K$, $\hat{M}_K\mapsto\hat{U}_K^\dagger\hat{M}_K\hat{U}_K$, so external leakage $\Gamma^2(\hat{P})$ never sees internal scrambling, while continuation from $\hat{V}_0$ anchors the local logical frame~\cite{SM}. The physical test is not that shallow depth bounds $\chi_V$, but whether minimizing Eq.~\eqref{eq:mpo_pythagorean} at $O(1)$ bond dimensions $(\chi_V,\chi_M)$ achieves intensive $O(10^{-3})$ leakage and accurate local dynamics inside a gapless volume-law continuum.

This defines two sequential channels [Fig.~\ref{fig:schematic}(b)]. Channel~A minimizes Eq.~\eqref{eq:mpo_pythagorean} via alternating Pauli least squares and $O(1)$-in-$N$ Riemannian/differentiable sweeps~\cite{Zhou2021PRA,Le2025Quantum,Barthel2025IsoTNSBP} to extract $(\hat{V},\hat{M}_K)$, with truncated-isometry accuracy certified directly by the exact $4$-copy contraction $\delta_{\mathrm{iso}}=[2^{-K}\Tr(\hat{V}^\dagger\hat{V}-\hat{I})^2]^{1/2}$~\cite{SM}. Channel~B applies a shallow ($L_W=3$) brickwall unitary $\hat{W}_K$ to rotate $\hat{M}_K$ toward the diagonal subalgebra $\hat{\Lambda}_K\in\mathrm{span}\{I,Z\}^{\otimes K}$ without altering $\hat{P}$, defining the ED-free $l$-bit obstruction $\epsilon_{\mathrm{int}}(\hat{M}_K)\equiv\min_{\hat{W}_K,\hat{\Lambda}_K}\|\hat{W}_K^\dagger\hat{M}_K\hat{W}_K-\hat{\Lambda}_K\|_F/\|\hat{M}_K\|_F$ and the genuine many-body ratio $\eta_{\mathrm{MB}}\equiv\epsilon_{\mathrm{int}}/\epsilon_{1\mathrm{q}}$ normalized by the exact optimal single-qubit rotation baseline $\epsilon_{1\mathrm{q}}$~\cite{SM}.

To realize this decoupling in a strictly two-body spin model, we study an $N=2K$ spin-$1/2$ ladder on rungs $(2m-1,2m)$:
\begin{align}
  \hat{H}(\lambda) &= \sum_{m=1}^{K}\!\big[\Omega_m(\cos\theta_m B_m+\sin\theta_m A_m) + h_x^{\mathrm{int}}\tilde{X}_m\big] \nonumber\\
  &\quad + \sum_{m=1}^{K} h_{z,m}^{\mathrm{eff}}\tilde{Z}_m + \sum_{m=1}^{K-1}\!\big(J_{\mathrm{int}} Z_{2m}Z_{2m+1} + \hat{h}_{m,m+1}^{\mathrm{def}}\big) \nonumber\\
  &\quad + \lambda\sum_{j=1}^{2K} g_j X_j.
  \label{eq:ladder}
\end{align}
Here $A_m=(Z_{2m-1}-Z_{2m})/2$ and $B_m=(X_{2m-1}X_{2m}+Y_{2m-1}Y_{2m})/2$ act solely on antiparallel rung defects and annihilate the logical rung subspace $\mathcal{S}_m=\mathrm{span}\{\ket{\uparrow\uparrow}_m,\ket{\downarrow\downarrow}_m\}$, on which $\tilde{X}_m=(X_{2m-1}X_{2m}-Y_{2m-1}Y_{2m})/2$ and $\tilde{Z}_m=(Z_{2m-1}+Z_{2m})/2$ act as logical Paulis. The inter-rung defect coupling $\hat{h}_{m,m+1}^{\mathrm{def}}$ breaks all global symmetries and turns $\mathcal{T}_0^\perp$ into an $E=0$-centered GOE chaotic sea via $\pm\Omega_m$ multi-defect cancellations ($\Omega_0=3.5$), while keeping single-rung excitations locally gapped~\cite{SM}. Disorder $h_{z,m}^{\mathrm{eff}}=h_z^{\mathrm{int}}+w_m$ ($w_m\in[-W,W]$) drives an internal crossover inside $\mathcal{T}_0=\bigotimes_m\mathcal{S}_m$ around $W_c\approx 1.4\ll\Omega_0$ between half-Page Phase~II ($W<W_c$) and area-law Phase~I ($W>W_c$).

\begin{figure*}[t]
  \centering
  \includegraphics[width=7.0in]{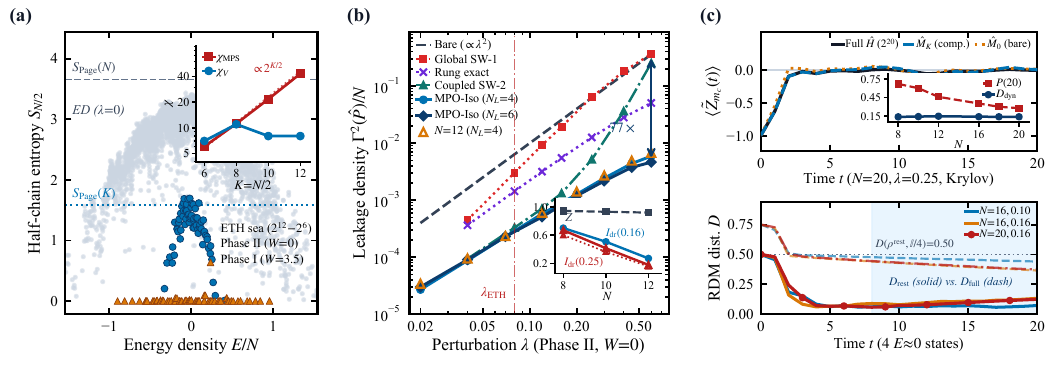}
  \caption{Volume-law Phase~II: MPS wall, melting survival, and beyond-ED dynamics. (a) Exact ED ($\lambda=0, N=12$) $S_{N/2}$ vs.\ $E/N$ for Phase~I (orange) and half-Page Phase~II (blue) in the ETH sea (gray); inset ($N=12\text{--}24$): $\chi_{\mathrm{MPS}}\propto 2^{K/2}$ vs.\ $\chi_V=7\text{--}11$. (b) Leakage $\Gamma^2(\hat{P})/N$ vs.\ SW baselines ($N=10,12$); inset: overlap $Z$ vs.\ dressed melting $I_{\mathrm{dr}}$. (c) Top: $N=20$ ($2^{20},\lambda=0.25$) un-postselected $\langle\tilde{Z}_{m_c}(t)\rangle$; inset ($N=8\text{--}20$): plunging $P(20)$ vs.\ flat RDM error $D_{\mathrm{dyn}}[0,20]$. Bottom: beyond-ED ($N=16,20$, $4$ $E\approx 0$ states) $D_{\mathrm{rest}}(t)$ vs.\ $D_{\mathrm{full}}(t)$ (restricted-equilibrium window shaded).}
  \label{fig:phase2}
\end{figure*}

Figure~\ref{fig:phase2}(a) exposes the entanglement wall in Phase~II ($W=0$): removing disorder eliminates mid-spectrum area-law eigenstates, lifting $\mathcal{T}_0$ onto a detached half-Page branch where single eigenstates of $\hat{M}_K$ require $\chi_{\mathrm{MPS}}\propto 2^{K/2}$ while $\hat{V}$ keeps $99.9\%$ weight at $\chi_V=7\text{--}11$ [inset]. Extending Channel~A to $N=80$ ($K=40$, a $2^{40}$-dimensional chaotic sector inside a $2^{80}$ sea, matching the $80$-site scale of single-state scar MPS~\cite{Zhang2023PRL}) confirms strictly intensive compression [Fig.~\ref{fig:beyond_ed}(c)]: across $N=12\to 80$ ($\lambda=0.16, N_L=4$), $\RMPO/N$ stays flat at $1.22\times 10^{-3}\to 1.62\times 10^{-3}$ ($15.9\text{--}16.8\times$ suppression at $\chi_V=16, \chi_M=6\text{--}10$), while exact $4$-copy certification drops $\delta_{\mathrm{iso}}$ from $3.61\times 10^{-5}$ ($\chi_V=16$) to $1.52\times 10^{-7}$ at $\chi_V=24$ ($68.8\,\mathrm{s}$ on $1$ CPU core)~\cite{SM}.

\textit{Survival past melting and beyond-ED local prethermalization.}---Because variational dressing spans only the local gap $\Omega_0$, the chaotic manifold persists well past perturbative SW breakdown [Fig.~\ref{fig:phase2}(b)]: global SW-1 diverges in the gapless sea, whereas \texttt{MPO-Iso} strips multi-rung virtual clouds to cut $\Gamma^2_{\mathrm{dr}}/N$ up to $77\times$ below bare ($\lambda=0.60$). Interestingly, because $\mathcal{T}_0$ is rung-factorized, all-order single-rung dressing already captures most local renormalization at $W=0$ (confirming the local-dressing mechanism while trailing \texttt{MPO-Iso} $6\text{--}8\times$ in leakage), yet breaks down catastrophically at doorway resonances ($W=4.5$: up to $5.4\times$ \emph{worse} than bare, where \texttt{MPO-Iso} stays $22\times$ lower)~\cite{SM}. Crucially, survival is not a trivial local rotation: at $N=12, \lambda=0.25$, subspace overlap $Z=2^{-K}\Tr(\hat{P}_0\hat{P}_{\mathrm{dr}})$ remains $0.92$, yet \emph{dressed} eigenstate weight $I_{\mathrm{dr}}=2^{-K}\sum_n\langle n|\hat{P}_{\mathrm{dr}}|n\rangle^2$ plunges to $0.18$ ($86\%$ of dressed eigenstates melted) [Fig.~\ref{fig:phase2}(b), inset~\cite{SM}].

Why does coherent dynamics outlive eigenstate melting? In the eigenbasis of $\hat{M}_K$, the propagator amplitude $C(t)=2^{-K}\Tr[e^{i\hat{M}_K t}\hat{V}^\dagger e^{-i\hat{H}t}\hat{V}]=\int e^{-i\Delta E\,t}L_{\mathrm{dr}}(\Delta E)\,d(\Delta E)$ is the Fourier transform of the dressed local density of states $L_{\mathrm{dr}}$, whose variance obeys the exact identity $\int(\Delta E)^2 L_{\mathrm{dr}}(\Delta E)\,d(\Delta E)=\RMPO$ (verified to $\le 5.6\times 10^{-17}$)~\cite{SM}. Minimizing $\RMPO$ strips off-shell virtual clouds near $|\omega|\sim\Omega_0$ while leaving slow on-shell Fermi's golden rule decay $\gamma_{\mathrm{FGR}}=2\pi J_P(0)$. Splitting $C(t)=C_{>0.5}+C_{\le 0.5}$ via Cauchy--Schwarz yields $|C_{\le 0.5}(t)|\ge|C(t)|-2^{-K}\sum_{w_n>0.5}w_n$, proving melted eigenstates ($w_n\le 0.5$) carry $\ge 86\%$ of $|C(20)|$ at $N=12,\lambda=0.25$~\cite{SM}.

Most strikingly, local predictability survives \emph{beyond both eigenstate melting and extensive global fidelity collapse} [Fig.~\ref{fig:phase2}(c)]. Using matrix-free sparse Krylov evolution up to $N=20$ ($2^{20}=1{,}048{,}576$, uniform $4$-state $E\approx 0$ ensembles at $N=16,18,20$; $8$ states at $N\le 12$), we prepare $\hat{V}\ket{s}$ and measure the bare central-rung spin $\tilde{Z}_{m_c}$ and $4\times 4$ single-rung reduced density matrix (RDM) $\rho_{m_c}(t)$ with \emph{no postselection}. At $\lambda=0.25$, global subspace retention $P_{E\approx 0}(20)$ plunges from $0.669$ ($N=8$) to $0.277$ ($N=20$, $>72\%$ global escape), yet intensive defect density locks at $n_{\mathrm{def}}(20)\approx 0.227$ and the dynamical RDM trace error $D_{\mathrm{dyn}}[0,20]=\langle\frac{1}{2}\|\rho_{m_c}(t)-\rho_{m_c}^{\mathrm{eff}}(t)\|_1\rangle$ stays strictly flat at $0.137\text{--}0.148$ across $N=8\text{--}20$ ($0.067\text{--}0.079$ at $\lambda=0.16$) [Fig.~\ref{fig:phase2}(c), top inset]. In the early non-equilibrium window $t\in[1,5]$ (immune to late-time self-averaging), swapping bare $\hat{M}_0\to\hat{M}_K$ cuts bare magnetization error $4.7\text{--}8.4\times$ across $N=10\text{--}20$ ($5.3\times$ at $N=20,\lambda=0.25$)~\cite{SM}. Simultaneously, the un-postselected RDM relaxes onto the restricted-equilibrium state $\rho_{m_c}^{\mathrm{rest}}=\Tr_{\setminus m_c}(2^{-K}\hat{P}_{\mathrm{dr}})$ rather than $\mathbb{I}_4/4$ [Fig.~\ref{fig:phase2}(c), bottom]: across $N=8\to 20$ ($\lambda=0.16$), $D_{\mathrm{rest}}[8,20]$ sharpens monotonically from $0.234\to 0.093$ while $D_{\mathrm{full}}[8,20]$ locks near $0.39\text{--}0.43$ ($0.067$ vs.\ $0.456$ at $N=16,\lambda=0.10$; $0.186$ vs.\ $0.313$ even at $N=20,\lambda=0.25$), extending local prethermal robustness~\cite{Yin2023PRL} into a globally gapless chaotic sea.

\begin{figure*}[t]
  \centering
  \includegraphics[width=7.0in]{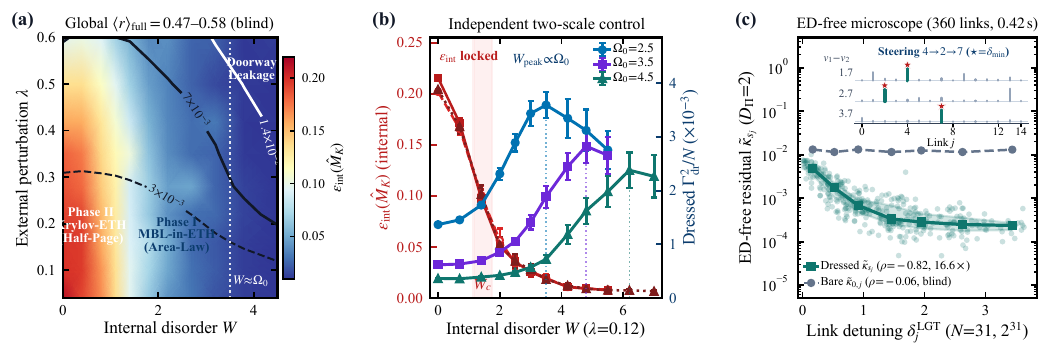}
  \caption{Two-scale control and ED-free doorway microscope. (a) Ladder $(W,\lambda)$ map ($N=10,\Omega_0=3.5$) via $\epsilon_{\mathrm{int}}(\hat{M}_K)$ and $\Gamma^2_{\mathrm{dr}}/N$ contours beneath a blind GOE sea. (b) Matched-seed gap sweep ($\Omega_0=2.5,3.5,4.5$): locked $W_c\approx 1.4$ vs.\ shifting $W_{\mathrm{peak}}\propto\Omega_0$. (c) ED-free $D_\Pi=2$ microscope at $N=31$ ($2^{31}$ LGT, $360$ links, $0.42\,\mathrm{s}$/chain): $\tilde{\kappa}_{s_j}$ vs.\ $\delta_j^{\mathrm{LGT}}$ ($\rho=-0.82$, $16.6\times$, shaded IQR) vs.\ blind bare $\tilde{\kappa}_{0,j}$; inset: fixed chain (\texttt{seed=108}) steering links $4\to 2\to 7$ ($\star=\delta_{\min}$).}
  \label{fig:phase_diagram}
\end{figure*}

\begin{figure*}[t]
  \centering
  \includegraphics[width=7.0in]{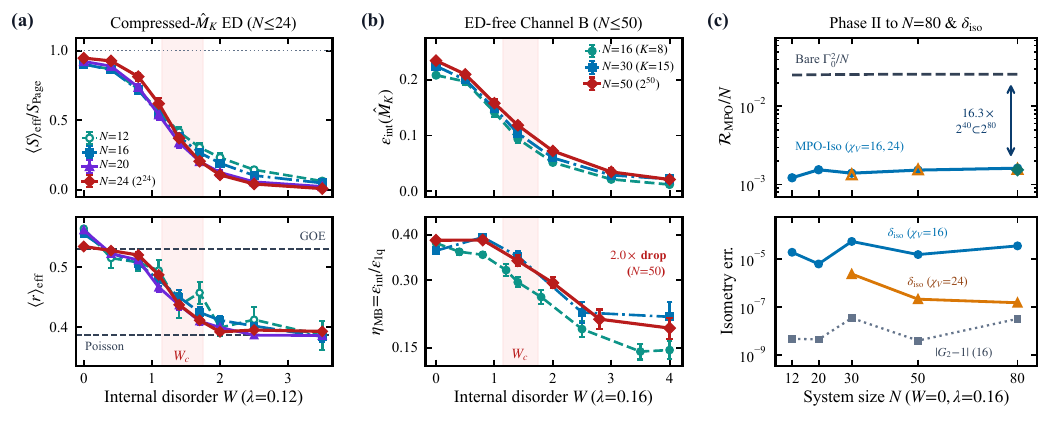}
  \caption{Hidden MBL-to-ETH crossover and scaling to $N=80$. (a) Compressed-$\hat{M}_K$ ED ($N=12\text{--}24$): $\langle S\rangle_{\mathrm{eff}}/S_{\mathrm{Page}}(K)$ (top) and $\langle r\rangle_{\mathrm{eff}}$ (bottom) sharpen near $W_c\approx 1.4$. (b) ED-free Channel~B $\epsilon_{\mathrm{int}}$ (top) and many-body ratio $\eta_{\mathrm{MB}}=\epsilon_{\mathrm{int}}/\epsilon_{1\mathrm{q}}$ (bottom, $2.0\times$ drop at $N=50$) for $N=16,30,50$. (c) Phase~II $\RMPO/N$ across $N=12\text{--}80$ ($2^{40}\subset 2^{80}$) vs.\ bare (top) and exact $4$-copy $\delta_{\mathrm{iso}}$ ($\to 1.5\times 10^{-7}$ at $\chi_V=24$) vs.\ $|G_2-1|$ (bottom).}
  \label{fig:beyond_ed}
\end{figure*}

\textit{Two-scale control, ED-free crossovers, and a $\mathbb{Z}_2$ gauge-theory doorway microscope.}---Because external escape is governed by local single-flip transitions rather than the $O(N)$ many-body bandwidth, internal chaos does not trigger resonant breakdown whenever local flip energies stay below $\Omega_0$. Charting $(W,\lambda)$ reveals all three regimes beneath a featureless GOE sea [Fig.~\ref{fig:phase_diagram}(a)]. Sweeping $\Omega_0\in\{2.5,3.5,4.5\}$ on matched disorder realizations locks $W_c\approx 1.4$ while shifting $\Gamma^2_{\mathrm{dr}}/N$ (and $\gamma_{\mathrm{FGR}}/N$) proportionally with $W_{\mathrm{peak}}\propto\Omega_0$ [Fig.~\ref{fig:phase_diagram}(b)~\cite{SM}]; across $W_c$, un-postselected magnetization memory retains an $11.2\times$ Phase-I/II contrast at $t=60$ ($N=12,\lambda=0.16$)~\cite{SM}.

Compressing onto $\hat{M}_K$ first enables ED of the effective $K$-qubit spectrum to $N=24$ ($2^{24}$ full space), sharpening $\langle S\rangle_{\mathrm{eff}}/S_{\mathrm{Page}}(K)$ and $\langle r\rangle_{\mathrm{eff}}$~\cite{Oganesyan2007PRB,Atas2013PRL} between GOE and Poisson around $W_c\approx 1.4$ [Fig.~\ref{fig:beyond_ed}(a)]~\cite{Abanin2019RMP,Morningstar2022PRB}. Past $N=24$, Channel~B bypasses diagonalization altogether to track the hidden crossover up to $N=50$ ($2^{25}$ states in $2^{50}$) [Fig.~\ref{fig:beyond_ed}(b)]: even after dividing out exact optimal single-qubit rotations $\epsilon_{1\mathrm{q}}$, the genuine many-body ratio $\eta_{\mathrm{MB}}$ stays flat in Phase~II before dropping $2.0\times$ across $W_c$ at $N=50$ ($0.388\to 0.194$, bottom)~\cite{SM}, serving as a scalable finite-depth crossover diagnostic~\cite{SM}.

Crucially, this framework transfers unmodified to a canonical $1\mathrm{D}$ $\mathbb{Z}_2$ lattice gauge theory (LGT) with dynamical matter and compliant gauge protection $c_m(1-G_m)$ ($c_{2r}=+v_1, c_{2r+1}=-v_2$) under matter and link gauge-breaking errors~\cite{Homeier2026PRB,Halimeh2021PRXQuantum,Brenes2018PRL,SM}. Unlike the ladder's rung-factorized encoding, the Gauss-law manifold $\{G_m=+1\}$ is intrinsically non-factorizable ($\chi_V(\hat{V}_0)=2$), so single-rung decoupling does not exist. Nevertheless, \texttt{MPO-Iso} suppresses leakage $29\text{--}106\times$ ($N=9,11$), improves beyond-ED un-postselected local gauge-link and matter-spin predictions at $N=15$ ($W=1.4,\lambda=0.30, P_{\mathrm{dr}}(20)=0.424$: MAE $0.071/0.072$ vs.\ $\hat{M}_0$ $0.085/0.099$), and tracks the hidden crossover ED-free to $N=31$ ($2^{31}$ space, unified $L_W=3$: $\eta_{\mathrm{MB}}=0.573\to 0.341$, $\delta_{\mathrm{iso}}=2.32\times 10^{-6}$ at $\chi_V=24$)~\cite{SM}.

Finally, projecting Eq.~\eqref{eq:mpo_pythagorean}'s variational residual onto exclusive single-link Gauss violations ($G_j=G_{j+1}=-1$, all other $G_m=+1$) via an exact $D_\Pi=2$ parity-check MPO $\hat{\Pi}_{s_j}$ defines an ED-free spatial microscope $\tilde{\kappa}_{s_j}\equiv 2^{-K}\|\hat{\Pi}_{s_j}(\hat{H}\hat{V}-\hat{V}\hat{M}_K)\|_F^2$ evaluated across all $K$ links in a single $O(N\chi_V^3 D_H^2)$ sweep~\cite{SM}. Validated against real-time Gauss-violation growth at $N=11$ ($\rho=+0.864$, $77.3\%$ Top-$1$~\cite{SM}), deploying $\tilde{\kappa}_{s_j}$ completely ED-free at $N=31$ ($2^{31}$ space, $24$ chains / $360$ links, $0.42\,\mathrm{s}$/chain) resolves local doorway detunings $\delta_j^{\mathrm{LGT}}=||h_j|-(v_1-v_2)|$ with $\rho=-0.816$ (vs.\ blind bare $-0.064$), a $16.6\times$ resonant/off-resonant contrast, and $16/24\,(66.7\%)$ Top-$1$ ($75.0\%$ Top-$2$) accuracy out of $15$ links [Fig.~\ref{fig:phase_diagram}(c)]. Sweeping $v_1-v_2=1.7\to 2.7\to 3.7$ on a fixed $N=31$ chain cleanly steers the residual spotlight across links $4\to 2\to 7$, matching $\arg\min_j\delta_j^{\mathrm{LGT}}$ $3/3$ without any analytical formula or diagonalization [inset].

\textit{Discussion and outlook.}---Shifting the compression target from individual eigenstates to the \emph{subspace embedding} dissolves the mid-spectrum entanglement barrier whenever locally off-resonant $O(1)$ gaps shelter a locally encoded manifold. Because $\hat{V}(\lambda)$ is itself a native shallow brickwall circuit, our results give quantum simulators~\cite{Adler2024Nature,Zhao2025PRX,Wang2025PRXQuantum} an actionable recipe to prepare dressed initial states, observe un-postselected restricted equilibrium past eigenstate melting, tune internal chaos independently of gap protection, and pinpoint weak-link breakdown doorways directly from compressed residuals~\cite{Homeier2026PRB}. Positioning \emph{embedding compressibility} as a variational organizing principle for prethermal matter opens natural routes to isometric-MPS encodings of combinatorial fragments (dipole-conserving or Rydberg-blockade sectors) and $2\mathrm{D}$ isometric tensor-network gauge theories~\cite{Barthel2025IsoTNSBP}. All code, verification scripts, and datasets are publicly available at \url{https://github.com/StudentsZhouPengfei/Area-Law-Embedding-of-Volume-Law-Chaos}.

\textit{Acknowledgments.}---P.-F.Z.\ acknowledges support from the Doctoral Student Special Program of the Young Elite Scientists Sponsorship Program by the China Association for Science and Technology (CAST). This work was supported in part by the NSFC (Grant No.~62175169 and No.~12404092) and Beijing Natural Science Foundation (Grant No.~1232025). S.-J.R.\ acknowledges support from the Peng Huanwu Visiting Professor Program, Chinese Academy of Sciences, and the Academy for Multidisciplinary Studies, Capital Normal University. The numerical simulations were partially performed on the robotic AI-Scientist platform of Chinese Academy of Sciences.

\bibliography{trackB_refs}

\clearpage
\onecolumngrid
\begin{center}
\textbf{\large Supplemental Material for ``Area-Law Embedding of Volume-Law Chaos in an Ergodic Sea''}\\[6pt]
Peng-Fei Zhou and Shi-Ju Ran\textsuperscript{*}\\
\textit{Center for Quantum Physics and Intelligent Sciences, Department of Physics, Capital Normal University, Beijing 100048, China}\\
{\small\textsuperscript{*}Corresponding author: \href{mailto:sjran@cnu.edu.cn}{sjran@cnu.edu.cn}}
\end{center}
\vspace{6pt}

\setcounter{secnumdepth}{1}
\setcounter{section}{0}
\setcounter{equation}{0}
\setcounter{figure}{0}
\setcounter{table}{0}
\renewcommand{\thesection}{S\arabic{section}}
\renewcommand{\theequation}{S\arabic{equation}}
\renewcommand{\thefigure}{S\arabic{figure}}
\renewcommand{\thetable}{S\arabic{table}}
\renewcommand{\theHsection}{S\arabic{section}}
\renewcommand{\theHequation}{S\arabic{equation}}
\renewcommand{\theHfigure}{S\arabic{figure}}
\renewcommand{\theHtable}{S\arabic{table}}

\section{Formalism, Exact 4-Copy Isometry Certification, and Channel-B Controls}
\label{sec:S1}

\textbf{Exact Pythagorean decomposition and Gram non-negativity.}---Let $\hat{V} : \mathbb{C}^{2^K} \to \mathbb{C}^{2^N}$ be a partial isometry ($\hat{V}^\dagger \hat{V} = \hat{I}_{2^K}$), with $\hat{P} = \hat{V}\hat{V}^\dagger$, $\hat{Q} = \hat{I} - \hat{P}$, and $\Heff = \hat{V}^\dagger\hat{H}\hat{V}$. For any Hermitian $K$-qubit MPO $\hat{M}_K$, since $\hat{Q}\hat{V} = 0$, the cross term in $\hat{H}\hat{V} - \hat{V}\hat{M}_K = \hat{Q}\hat{H}\hat{V} + \hat{V}(\Heff - \hat{M}_K)$ vanishes identically:
\begin{equation}
  \RMPO(\hat{V}, \hat{M}_K) = \frac{1}{2^K}\left\|\hat{Q}\hat{H}\hat{V}\right\|_F^2 + \frac{1}{2^K}\left\|\Heff - \hat{M}_K\right\|_F^2
  = \Gamma^2(\hat{P}) + \Rloc.
  \label{eq:S_pyth}
\end{equation}
Expanding $\hat{M}_K = \sum_{\bm{\alpha}\in\{0,1,2,3\}^K} M_K(\bm{\alpha})\,\sigma_{\alpha_1}\otimes\cdots\otimes\sigma_{\alpha_K}$ in the orthonormal Pauli basis with real MPS tensors $M^{[j]}\in\mathbb{R}^{\chi_{j-1}\times 4\times\chi_j}$ guarantees exact Hermiticity and $2^{-K}\Tr(\hat{M}_K^2)=\braket{M_K}{M_K}$. Under finite-$\chi_V$ spatial bond truncation of the isometric tensor train (ITT), $\hat{V}^\dagger\hat{V}$ can deviate slightly from $\hat{I}_{2^K}$ (and spatial SVD across a bond cut does not in general enforce $\hat{V}^\dagger\hat{V}\preceq\hat{I}_{2^K}$). Evaluating the exact Gram norm $T_2 = 2^{-K}\Tr(\hat{M}_K^\dagger\hat{V}^\dagger\hat{V}\hat{M}_K)$ alongside $T_1 = 2^{-K}\Tr(\hat{V}^\dagger\hat{H}^2\hat{V})$ and $T_3 = 2^{-K}\mathrm{Re}\,\Tr(\hat{H}\hat{V}\hat{M}_K\hat{V}^\dagger)$ keeps $\RMPO = 2^{-K}\|\hat{H}\hat{V}-\hat{V}\hat{M}_K\|_F^2 = T_1 + T_2 - 2T_3 \ge 0$ strictly non-negative for \emph{any} truncated matrix $\hat{V}$. Restricting $\alpha_j\in\{0,3\}$ ($\mathrm{span}\{I,Z\}^{\otimes K}$) yields the Abelian diagonal channel $\Rdiag = \Gamma^2(\hat{P}) + \Rint$.

\textbf{Exact 4-copy isometry error $\delta_{\mathrm{iso}}$ and cancellation-free SVD bound.}---Measuring only the normalized trace drift $|G_2 - 1|$, where $G_2 \equiv 2^{-K}\Tr(\hat{V}^\dagger\hat{V})$, can mask $O(\sqrt{\Delta_{\mathrm{tr}}})$ eigenvalue deviations of $\hat{V}^\dagger\hat{V}$ around unity because $1 - G_2 = O(\delta_{\mathrm{iso}}^2)$ when opposite-sign eigenvalue errors cancel or scale quadratically. We therefore certify truncated isometries directly via the exact Frobenius isometry error
\begin{equation}
  \delta_{\mathrm{iso}}^2 \equiv \frac{1}{2^K}\Tr\!\left[(\hat{V}^\dagger\hat{V}-\hat{I}_{2^K})^2\right]
  = G_4 - 2G_2 + 1, \qquad
  G_4 \equiv \frac{1}{2^K}\Tr\!\left[(\hat{V}^\dagger\hat{V})^2\right].
  \label{eq:S_delta_iso}
\end{equation}
For an ITT with site tensors $V^{[s]}_{a,p,q,d}$ (physical index $p\in\{0,1\}$, logical index $q$ of dimension $d_{\mathrm{in}}=2$ on logical sites and $1$ on ancillas), $G_4$ is contracted \emph{exactly} without approximation by propagating a $4$-copy transfer tensor $E_{A_1,a_1,A_2,a_2}$ of shape $(\chi_V,\chi_V,\chi_V,\chi_V)$ in $O(N\chi_V^5)$ operations (costing $<0.3\,\mathrm{s}$ at $\chi_V=16$ and $\sim 2\,\mathrm{s}$ at $\chi_V=24$ even at $N=80$), multiplying by $1/2$ \emph{once} per logical site:
\begin{equation}
  E'_{D_1,d_1,D_2,d_2} = c_s \sum_{\substack{A_1,a_1,A_2,a_2\\p_1,p_2,q_1,q_2}}
  E_{A_1,a_1,A_2,a_2} (V^{[s]}_{A_1,p_1,q_1,D_1})^* V^{[s]}_{a_1,p_1,q_2,d_1}
  (V^{[s]}_{A_2,p_2,q_2,D_2})^* V^{[s]}_{a_2,p_2,q_1,d_2},
\end{equation}
with $c_s = 1/2$ for $s\in\mathcal{K}$ and $c_s = 1$ otherwise. Against dense $2^K\times 2^K$ Gram matrices on a deliberately truncated $\chi_V=2$ ITT at $N=6$ ($\delta_{\mathrm{iso}}=0.812703$), Eq.~\eqref{eq:S_delta_iso} agrees to $1.11\times 10^{-16}$ (Table~\ref{tab:n6_verify}). As an independent cancellation-free audit, we also accumulate the relative Frobenius weight discarded at every SVD cut during final circuit evolution, $\epsilon_{\mathrm{SVD}}\equiv\sum_t (\sum_{i>\chi_V} s_{t,i}^2 / \sum_i s_{t,i}^2)^{1/2}$, which rigorously bounds $\delta_{\mathrm{iso}}\le 2\epsilon_{\mathrm{SVD}}+\epsilon_{\mathrm{SVD}}^2$ (Table~\ref{tab:largeN_conv}). At $N=80$, $|G_2-1|$ is indeed three to five orders of magnitude smaller than true $\delta_{\mathrm{iso}}$ ($3.22\times 10^{-8}$ vs.\ $3.61\times 10^{-5}$ at $\chi_V=16$; $6.96\times 10^{-13}$ vs.\ $1.52\times 10^{-7}$ at $\chi_V=24$), demonstrating why exact $\delta_{\mathrm{iso}}$ certification is essential.

\begin{figure}[htbp]
  \centering
  \includegraphics[width=7.0in]{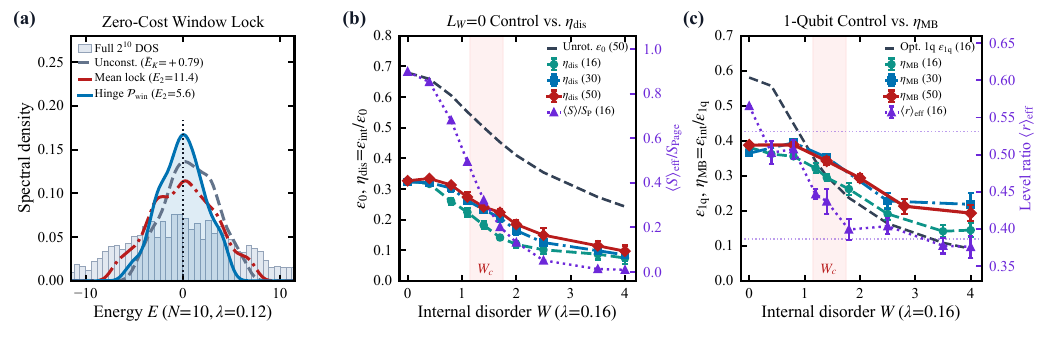}
  \caption{Algorithmic and Channel-B controls. (a) Spectral-window ablation at $N=10$ ($\lambda=0.12$, Phase~II, random starts): hinge lock $\mathcal{P}_{\mathrm{win}}$ pins cleanly at $E=0$ ($E_2=5.6$). (b) Unrotated $L_W=0$ baseline $\epsilon_0$ ($N=50$, dashed) vs.\ scale-free $\eta_{\mathrm{dis}}$ ($N=16,30,50$, $\lambda=0.16$) and $N=16$ $\langle S\rangle_{\mathrm{eff}}/S_{\mathrm{Page}}(K)$. (c) Exact $SU(2)^K$ single-qubit baseline $\epsilon_{1\mathrm{q}}$ ($N=16$, dashed) vs.\ genuine many-body ratio $\eta_{\mathrm{MB}}=\epsilon_{\mathrm{int}}/\epsilon_{1\mathrm{q}}$ across $N=16$ ($6$ seeds), $N=30$ ($3$ seeds), and $N=50$ ($4$ seeds), paired with $N=16$ $\langle r\rangle_{\mathrm{eff}}$.}
  \label{fig:S1}
\end{figure}

\textbf{Intra-subspace gauge freedom, isometric primitives, and Channel-B controls.}---Under any internal $K$-qubit unitary rotation $(\hat{V},\hat{M}_K)\mapsto(\hat{V}\hat{U}_K,\hat{U}_K^\dagger\hat{M}_K\hat{U}_K)$, the projector $\hat{P}$, leakage $\Gamma^2(\hat{P})$, residuals $\RMPO,\Rloc$, and spectrum of $\hat{M}_K$ ($\langle r\rangle_{\mathrm{eff}}$) are strictly invariant. By contrast, bipartite entanglement $\langle S\rangle_{\mathrm{eff}}$ requires a fixed bipartition frame, and fixed-depth ($L_W=3$) Channel~B $\epsilon_{\mathrm{int}}(\hat{M}_K)$ is invariant only under factorized single-qubit rotations $\bigotimes_m u_m$; continuation from the local encoding $\hat{V}_0$ anchors this tensor-product frame. Optimization combines one-sided $3$-qubit gate evolution ($O(\chi_V^2\cdot 8^2\cdot d_{\mathrm{blk}})$), closed-form $1$-site mixed-canonical Pauli-ALS, differentiable Lie-group Adam updates, and $O(1)$-in-$N$ cached-environment Riemannian sweeps, guarded against band-edge or bimodal collapse by the zero-cost second-moment hinge lock $\mathcal{P}_{\mathrm{win}}(\hat{V})=\mu\max(0,\mathcal{E}_2^{\mathrm{tot}}-\Delta_w^2)$ with $\mathcal{E}_2^{\mathrm{tot}}=2^{-K}\Tr[\hat{V}^\dagger(\hat{H}-E_0\hat{I})^2\hat{V}]$ [Fig.~\ref{fig:S1}(a)].

For Channel~B ($L_W=3$ brickwall unitary $\hat{W}_K$, $\chi_W=10$, $\chi_\Lambda=6$), normalizing by $\|\hat{M}_K\|_F$ causes the unrotated ($L_W=0$) off-diagonal fraction $\epsilon_0=\|\hat{M}_K-\mathrm{diag}(\hat{M}_K)\|_F/\|\hat{M}_K\|_F$ to drop with $W$; dividing out $\epsilon_0$ yields $\eta_{\mathrm{dis}}=\epsilon_{\mathrm{int}}/\epsilon_0$, which stays flat in Phase~II before dropping $3.4\text{--}4.4\times$ across $W_c\approx 1.4$ through $N=50$ [Fig.~\ref{fig:S1}(b)]. To further eliminate trivial single-qubit alignment to strong random fields, we compute the exact optimal independent single-qubit rotation baseline $\epsilon_{1\mathrm{q}}(\hat{M}_K)=\min_{u_m\in SU(2)}\|\hat{U}_{1\mathrm{q}}^\dagger\hat{M}_K\hat{U}_{1\mathrm{q}}-\mathrm{diag}(\cdot)\|_F/\|\hat{M}_K\|_F$ via exact zero-truncation $3\times 3$ Pauli-MPS coordinate eigen-sweeps (validated at $K=4$ against dense $SU(2)^K$ conjugation to $6.4\times 10^{-16}$). Figure~\ref{fig:S1}(c) shows the complete $N=16, 30, 50$ genuine many-body ratio $\eta_{\mathrm{MB}}\equiv\epsilon_{\mathrm{int}}/\epsilon_{1\mathrm{q}}$: at $N=50$ ($4$ seeds, unified Ch.~A \texttt{n\_iters=55, als\_every=12}, Ch.~B $L_W=3$, $\max\delta_{\mathrm{iso}}\le 3.0\times 10^{-5}$), $\eta_{\mathrm{MB}}$ maintains a flat chaotic plateau at $W=0, 0.8$ ($0.388, 0.388\pm 0.004$) before dropping $2.0\times$ across $W_c$ to $0.343\pm 0.012$ ($W=1.4$), $0.294\pm 0.012$ ($2.0$), $0.213\pm 0.021$ ($2.8$), and $0.194\pm 0.023$ ($4.0$). Mild upward drift with $N$ at fixed $L_W=3$ due to rare resonances beyond depth $3$ establishes $\epsilon_{\mathrm{int}}$ and $\eta_{\mathrm{MB}}$ as scalable finite-depth crossover diagnostics rather than asymptotic $N\to\infty$ order parameters.

\section{Two-Body Ladder Model, Machine-Precision Benchmarks, and Scaling to \texorpdfstring{$N=80$}{N=80}}
\label{sec:S2}

\textbf{Exact $D_H=6$ MPO and production parameters.}---For $N=2K$ spins on rungs $(2m-1,2m)$ ($m=1,\dots,K$), Eq.~(2) of the main text expands into strictly $1$- and $2$-body physical spin terms:
\begin{align}
  \text{Intra-rung:}\quad & c_{xx,m} X_{2m-1}X_{2m} + c_{yy,m} Y_{2m-1}Y_{2m} + c_{z,a,m} Z_{2m-1} + c_{z,b,m} Z_{2m}, \nonumber\\
  \text{Inter-rung:}\quad & \hat{h}_{m,m+1}^{\mathrm{def}} + J_{\mathrm{int}} Z_{2m}Z_{2m+1}
  = A_m O_{m+1}^{(r)} + O_m^{(l)} A_{m+1} + J_{aa,m} A_m A_{m+1} + J_{\mathrm{int}} Z_{2m}Z_{2m+1},
\end{align}
with $c_{xx,m}=\frac{1}{2}(\gamma_m+h_x^{\mathrm{int}})$, $c_{yy,m}=\frac{1}{2}(\gamma_m-h_x^{\mathrm{int}})$, $c_{z,a,m}=\frac{1}{2}(h_{z,m}^{\mathrm{eff}}+\delta_m)$, $c_{z,b,m}=\frac{1}{2}(h_{z,m}^{\mathrm{eff}}-\delta_m)$, $\gamma_m=\Omega_m\cos\theta_m$, $\delta_m=\Omega_m\sin\theta_m$, $A_m=\frac{1}{2}(Z_{2m-1}-Z_{2m})$, $O_m^{(l)}=h_{x,m}^{(l)}X_{2m}+h_{z,m}^{(l)}Z_{2m}$, and $O_{m+1}^{(r)}=h_{x,m}^{(r)}X_{2m+1}+h_{z,m}^{(r)}Z_{2m+1}$. The exact MPO bond dimensions are $D_{\mathrm{inter}}=5$ and $D_{\mathrm{intra}}=6$. With golden ratio $\varphi=(\sqrt{5}-1)/2$: $\Omega_m=\Omega_0[1+0.06\cos(2\pi\varphi m)]$ (default $\Omega_0=3.5$), $\theta_m=0.50+0.12\sin(2\pi\varphi m)$, $\alpha_m=1+0.12\cos(2\pi\varphi m+0.2)$, $\beta_m=1+0.12\sin(2\pi\varphi m+0.5)$, $h_{x,m}^{(r)}=0.75\alpha_m$, $h_{z,m}^{(r)}=0.45\beta_m$, $h_{x,m}^{(l)}=0.75\beta_m$, $h_{z,m}^{(l)}=0.45\alpha_m$, $J_{aa,m}=1.3\alpha_m$, $J_{\mathrm{int}}=0.50$, $h_x^{\mathrm{int}}=0.525$, $h_{z,m}^{\mathrm{eff}}=0.25+\delta_{\mathrm{bdry}}(m)+w_m$ ($\delta_{\mathrm{bdry}}(1)=+0.14$, $\delta_{\mathrm{bdry}}(K)=-0.09$, $w_m\sim\mathrm{Uniform}[-W,W]$), and $g_j=1+0.15\cos(2\pi\varphi j)$. The dimer encoding $\hat{V}_0$ places logical qubits on even indices $\mathcal{K}=\{0,2,\dots,2K-2\}$ ($\chi_V=2$); production runs use $N_L=4$ $3$-qubit brickwall sublayers ($\Delta_w=1.6\sqrt{K(J_{\mathrm{int}}^2+(h_x^{\mathrm{int}})^2+0.3^2+W^2/3)+4.0}$ for $N\ge 12$, $1.5\sqrt{\cdots+3.0}$ for $N=10$, $\mu=2.0$). Disorder ensembles for $W>0$ use $4$ seeds on the $11\times 9$ grid [Fig.~3(a)], $8$ matched seeds in Fig.~3(b), $24/24/20/12$ seeds for $N=12/16/20/24$ in Fig.~4(a), and $8/6/4$ seeds for $N=16/30/50$ in Fig.~4(b).

\textbf{Verification, $N=80$ scaling, and scope separation.}---Table~\ref{tab:n6_verify} documents machine-precision ($10^{-16}\text{--}10^{-14}$) unit tests for all TNVD contractions, sparse CSR Hamiltonians, matrix-free ITT operations, exact $4$-copy $\delta_{\mathrm{iso}}$, and the $D_\Pi=2$ parity-check MPO residual extractor. Table~\ref{tab:largeN_conv} presents the unified Phase-II scaling audit (\texttt{n\_iters=55, als\_every=12, lr=0.06}) up to $N=80$ ($K=40$, $2^{40}$ chaotic sector inside $2^{80}$): $\RMPO/N$ remains size-intensive ($1.22\text{--}1.62\times 10^{-3}$, $15.9\text{--}20.7\times$ below bare), $\chi_V=16\to 24$ drives exact $\delta_{\mathrm{iso}}$ down $240\times$ to $1.52\times 10^{-7}$ at $N=80$ (slight $\sim 1\text{--}2\%$ non-monotonic fluctuations in $\RMPO/N$ across $\chi_V$ reflect different random initialization seeds \texttt{200+N+chi\_V+chi\_M+N\_L}), and $1$-core CPU runtime scales cleanly linearly with $N$ ($8.2\,\mathrm{s}\to 62.9\,\mathrm{s}$). Exact dense checks confirm $\Rloc/N=1.43\times 10^{-7}$ vs.\ $\Gamma^2/N=1.114\times 10^{-3}$ ($N=12,\lambda=0.16$). Blind discovery at $N=8$ from $12$ random $U(8)$ starts succeeds on $1/12$ seeds in Phase~II (overlap $0.994$ at $\lambda=0.08$) but traps under strong disorder ($W=2.5$: $0/12$), motivating continuation from $\hat{V}_0$. Throughout this work, scope boundaries are explicit: full-space ED spans $N\le 12$ (ladder) and $N\le 11$ (LGT); matrix-free sparse-Krylov full-space real-time dynamics spans $N=16, 18, 20$ (ladder) and $N=15$ (LGT); compressed-$\hat{M}_K$ ED spans $N=12\text{--}24$ ($N=15\text{--}21$ LGT); ED-free Channel-B crossover diagnostics span $N\le 50$ (ladder) and $N\le 31$ (LGT); and Phase-II Channel-A embedding certification extends to $N=80$.

\begin{table}[htbp]
\centering
\caption{Exact machine-precision unit self-tests against dense matrices across all core and elevation primitives.}
\label{tab:n6_verify}
\resizebox{\textwidth}{!}{%
\begin{tabular}{@{}lcc@{}}
\toprule
Verification Check & Contiguous $\{2,3\}$ & Non-contiguous $\{1,4\}$ \\
\midrule
Exact $D_H=6$ ladder MPO vs.\ dense $\hat{H}$ ($N=6$) & \multicolumn{2}{c}{$4.59\times 10^{-15}$} \\
Isometry $\|\hat{V}^\dagger\hat{V}-\hat{I}_4\|_F$ ($N=6$) & $3.77\times 10^{-15}$ & $5.46\times 10^{-15}$ \\
Max error in $T_1, T_2, T_3, \RMPO, \Gamma^2, \Rloc$ ($N=6$) & $2.49\times 10^{-14}$ & $1.07\times 10^{-14}$ \\
$1$-site Pauli-ALS (full / \texttt{diag\_only}) ($N=6$) & $1.66\times 10^{-15}$ / $1.10\times 10^{-15}$ & $2.44\times 10^{-15}$ / $2.53\times 10^{-15}$ \\
Exact $4$-copy $\delta_{\mathrm{iso}}$ on truncated $\chi_V=2$ ITT ($N=6$, $\delta_{\mathrm{iso}}=0.813$) & \multicolumn{2}{c}{$1.11\times 10^{-16}$ ($G_2$: $0.0$; $G_4$: $1.39\times 10^{-17}$)} \\
Sparse CSR $\hat{H}$ vs.\ exact MPO (Ladder $N=8$ / $\mathbb{Z}_2$ LGT $N=9$) & \multicolumn{2}{c}{$3.55\times 10^{-15}$ / $1.42\times 10^{-14}$} \\
Matrix-free ITT basis / apply / project / $4\times 4$ RDM ($N=8$) & \multicolumn{2}{c}{$2.94\times 10^{-16}$ / $2.67\times 10^{-15}$ / $3.04\times 10^{-15}$ / $1.05\times 10^{-16}$} \\
ED-free $D_\Pi=2$ parity-check MPO $\tilde{\kappa}_{s_j}$ vs.\ dense ($N=9$ LGT) & \multicolumn{2}{c}{phys: $4.44\times 10^{-16}$ / links: $2.33\times 10^{-15}$ / matter: $4.00\times 10^{-15}$} \\
\bottomrule
\end{tabular}}
\end{table}

\begin{table}[htbp]
\centering
\caption{Unified Phase-II Channel~A scaling up to $N=80$ ($K=40$ in $2^{80}$, $W=0, \lambda=0.16$, \texttt{n\_iters=55, als\_every=12}) with exact $4$-copy isometry error $\delta_{\mathrm{iso}}$, trace drift $|G_2-1|$, cancellation-free SVD upper bound, and isolated $1$-core CPU runtime.}
\label{tab:largeN_conv}
\resizebox{\textwidth}{!}{%
\begin{tabular}{@{}ccccccccc@{}}
\toprule
$N$ ($K$) & $(\chi_V,\chi_M,N_L)$ & $\RMPO/N$ & Supp. & Exact $\delta_{\mathrm{iso}}$ & $|G_2-1|$ & SVD bound & 1-core CPU (s) \\
\midrule
$12$ ($6$)  & $(16,6,4)$  & $1.2202\times 10^{-3}$ & $20.7\times$ & $1.95\times 10^{-5}$ & $4.75\times 10^{-9}$  & $2.55\times 10^{-4}$ & $8.2$ \\
$20$ ($10$) & $(16,6,4)$  & $1.5469\times 10^{-3}$ & $16.5\times$ & $6.34\times 10^{-6}$ & $4.44\times 10^{-9}$  & $2.83\times 10^{-4}$ & $13.1$ \\
$30$ ($15$) & $(16,6,4)$  & $1.3982\times 10^{-3}$ & $18.3\times$ & $5.53\times 10^{-5}$ & $3.48\times 10^{-8}$  & $1.23\times 10^{-3}$ & $29.5$ \\
$30$ ($15$) & $(24,6,4)$  & $1.3407\times 10^{-3}$ & $19.1\times$ & $2.40\times 10^{-6}$ & $1.29\times 10^{-10}$ & $7.01\times 10^{-5}$ & $44.2$ \\
$30$ ($15$) & $(16,6,6)$  & $1.5918\times 10^{-3}$ & $16.1\times$ & $2.16\times 10^{-4}$ & $5.60\times 10^{-7}$  & $7.20\times 10^{-3}$ & $35.8$ \\
$50$ ($25$) & $(16,6,4)$  & $1.5300\times 10^{-3}$ & $16.9\times$ & $1.56\times 10^{-5}$ & $3.99\times 10^{-9}$  & $4.65\times 10^{-4}$ & $41.4$ \\
$50$ ($25$) & $(24,6,4)$  & $1.5541\times 10^{-3}$ & $16.7\times$ & $2.14\times 10^{-7}$ & $6.62\times 10^{-13}$ & $3.65\times 10^{-6}$ & $44.5$ \\
$80$ ($40$) & $(16,6,4)$  & $1.6193\times 10^{-3}$ & $15.9\times$ & $3.61\times 10^{-5}$ & $3.22\times 10^{-8}$  & $1.61\times 10^{-3}$ & $62.9$ \\
$80$ ($40$) & $(16,10,4)$ & $1.5376\times 10^{-3}$ & $16.8\times$ & $1.61\times 10^{-5}$ & $8.73\times 10^{-9}$  & $8.98\times 10^{-4}$ & $72.0$ \\
$80$ ($40$) & $(24,6,4)$  & $1.5865\times 10^{-3}$ & $16.3\times$ & $\mathbf{1.52\times 10^{-7}}$ & $6.96\times 10^{-13}$ & $3.94\times 10^{-6}$ & $68.8$ \\
\bottomrule
\end{tabular}}
\end{table}

\section{Spectral Leakage, LDOS Variance Identity, Melted-State Coherence, and SW Boundaries}
\label{sec:S3}

\begin{figure}[htbp]
  \centering
  \includegraphics[width=7.0in]{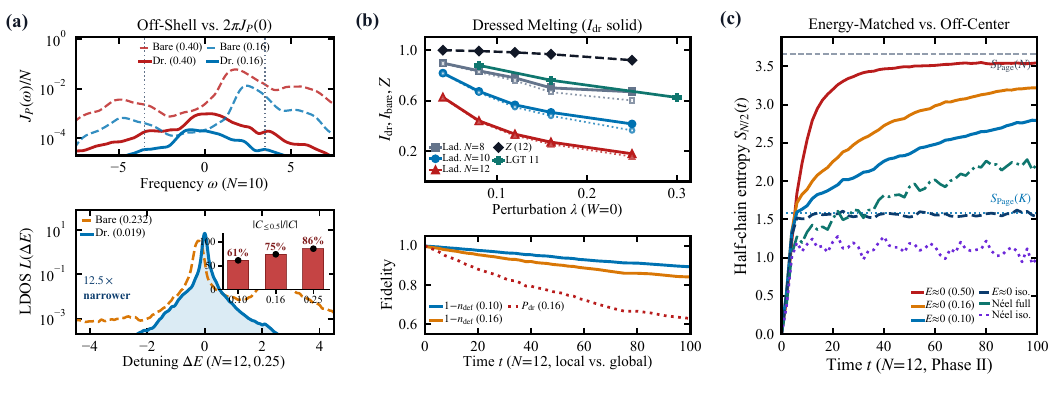}
  \caption{Spectral leakage, LDOS narrowing, dressed melting, and half-chain entropy audits. (a) Top: $J_P(\omega)/N$ at $N=10$ ($W=0$). Bottom: $N=12,\lambda=0.25$ LDOS $L_{\mathrm{dr}}(\Delta E)$ vs.\ $L_{\mathrm{bare}}(\Delta E)$ ($12.5\times$ narrower HWHM); inset: exact melted-eigenstate coherent amplitude fraction $|C_{\le 0.5}|/|C|$ (bars) vs.\ Cauchy--Schwarz lower bound (dots). (b) Top: unified $I_{\mathrm{dr}}$ (solid) vs.\ $I_{\mathrm{bare}}$ (dotted) and $Z\ge 0.919$. Bottom: $N=12$ intensive $1-n_{\mathrm{def}}(t)$ vs.\ extensive $P_{\mathrm{dr}}(t)$. (c) $N=12$ $S_{N/2}(t)$ for $E\approx 0$ vs.\ off-center N\'eel.}
  \label{fig:S2}
\end{figure}

\textbf{Spectral leakage $J_P(\omega)$ and LDOS variance identity.}---Defining the spectral leakage density $J_P(\omega) = 2^{-K}\sum_{a,b}|\bra{q_b}\hat{H}\ket{p_a}|^2 \delta(\omega-E_b^Q+E_a^P)$ separates short-time curvature $\Gamma^2(\hat{P})=\int J_P(\omega)\,d\omega$ from on-shell FGR decay $\gamma_{\mathrm{FGR}}=2\pi J_P(0)$. Because $(E_q-E_p)S_{qp}=0$ on shell, quasi-local dressing strips $96.6\%$ of off-shell virtual clouds near $|\omega|\approx\Omega_0$ at $N=10,\lambda=0.16$ ($83.7\%$ at $0.40$) while leaving incompressible $\gamma_{\mathrm{FGR}}$ only modestly shifted [Fig.~\ref{fig:S2}(a), top]. In the eigenbasis $\hat{M}_K\ket{a}=\epsilon_a\ket{a}$, the dressed local density of states (LDOS) and coherent propagator amplitude satisfy
\begin{align}
  L_{\mathrm{dr}}(\Delta E) &\equiv \frac{1}{2^K}\sum_{a,n}|\langle n|\hat{V}|a\rangle|^2\,\delta\!\left(\Delta E - (E_n-\epsilon_a)\right), \nonumber\\
  C(t) &\equiv \frac{1}{2^K}\Tr\!\left[e^{i\hat{M}_K t}\hat{V}^\dagger e^{-i\hat{H}t}\hat{V}\right] = \int_{-\infty}^{\infty} e^{-i\Delta E\,t} L_{\mathrm{dr}}(\Delta E)\,d(\Delta E),
\end{align}
yielding the exact variance identity $\int (\Delta E)^2 L_{\mathrm{dr}}(\Delta E)\,d(\Delta E)=\RMPO=\Gamma^2+\Rloc$ (verified to $\le 5.6\times 10^{-17}$ across $N=8,10,12$). At $N=12,\lambda=0.25$ [Fig.~\ref{fig:S2}(a), bottom], dressing narrows the LDOS HWHM $12.5\times$ ($0.232\to 0.019$, lifting core weight $|\Delta E|<0.25$ from $57.1\%\to 96.0\%$).

\textbf{Unified dressed melting and melted-state coherence bound.}---On the exact same unified isometry ($\chi_V=18$ at $N=12$), overlap $Z=2^{-K}\Tr(\hat{P}_0\hat{P}_{\mathrm{dr}})$ stays $0.966$ ($\lambda=0.16$) and $0.919$ ($\lambda=0.25$) while dressed eigenstate weight $I_{\mathrm{dr}}=2^{-K}\sum_n w_n^2$ collapses exponentially with $N$---from $0.700\to 0.271$ ($0.16$) and $0.669\to 0.179$ ($0.25$, $f_{>0.5}=9/64$, $86\%$ melted) [Fig.~\ref{fig:S2}(b)]. Applying Cauchy--Schwarz per eigenstate yields $|C_{\le 0.5}(t)| \ge |C(t)| - 2^{-K}\sum_{w_n>0.5}w_n$, proving melted eigenstates ($w_n\le 0.5$) supply $\ge 61.3\%$ (actual $61.5\%$) at $\lambda=0.10$, $\ge 74.2\%$ ($74.5\%$) at $0.16$, and $\ge 86.0\%$ ($86.2\%$) at $0.25$ at $t=20$ [Fig.~\ref{fig:S2}(a), bottom inset]. Figure~\ref{fig:S2}(c) compares energy-matched ($E\approx 0$) vs.\ off-center N\'eel ($E=-2.3$) half-chain entanglement $S_{N/2}(t)$.

\textbf{Strong-coupling SW benchmarks and honest single-rung exact boundary.}---Table~\ref{tab:sw_bench} compares \texttt{MPO-Iso} ($N=10$) against six SW baselines (with $W=4.5$ optimal-unitary upper bound $F_{\max}(t)=(\Tr B)^2/(2^K\Tr B^2)$ separating coherent phase error from tiny non-unitary heterogeneity $1-F_{\max}=0.066$). Additionally, we directly compare un-postselected local observables ($\tilde{Z}_{m_c}$, two-rung $\tilde{Z}_{m_c}\tilde{Z}_{m_c+1}$, and transverse $\tilde{X}_{m_c}$) between \texttt{MPO-Iso} and all-order single-rung exact decoupling (\texttt{RungExact}) [Fig.~\ref{fig:S3}(c), bottom]. At $W=0$ ($N=12, \lambda=0.25, 0.40$), because the ladder's bare manifold $\mathcal{T}_0=\bigotimes_m\mathcal{S}_m$ factorizes on rungs, \texttt{RungExact} already captures $\sim 85\text{--}90\%$ of local observable accuracy ($\tilde{Z}_{m_c}$ MAE $0.0464$ vs.\ $0.0405$ at $\lambda=0.25$; $0.0767$ vs.\ $0.0692$ at $0.40$; $\tilde{Z}\tilde{Z}$ $0.0543\to 0.0466$ and $0.0892\to 0.0802$), while \texttt{MPO-Iso} cuts residual leakage a further $6.2\text{--}6.8\times$. By contrast, in the doorway-resonant regime ($N=10, W=4.5, \lambda=0.12$, $4$ seeds), \texttt{RungExact} suffers catastrophic single-rung resonance breakdown---mean $\Gamma^2/N=3.48\times 10^{-2}$ ($2.4\times$ \emph{worse} than bare $1.44\times 10^{-2}$; peaking on \texttt{seed=103} at $7.76\times 10^{-2}$, $5.4\times$ worse than bare, with $\tilde{Z}_{m_c}$ MAE $0.448$)---whereas \texttt{MPO-Iso} automatically regularizes the resonance ($13\times$ lower mean leakage $2.67\times 10^{-3}$; $22\times$ lower on \texttt{seed=103} with $\tilde{Z}_{m_c}$ MAE $0.279$ and $\tilde{X}_{m_c}$ cut $0.0689\to 0.0238$ on \texttt{seed=101}).

\begin{table}[htbp]
\centering
\caption{Ladder $N=10$ comparison of leakage density $\Gamma^2/N$ and propagator fidelity $F_{\mathrm{dyn}}(t=20)$ across strong-coupling SW benchmarks vs.\ variational \texttt{MPO-Iso} ($N_L=4,6$, $65$-iter budget; Fig.~2(b) reaches $4.64\times 10^{-3}$ at $\lambda=0.60$). At $W=4.5$, parenthetical values give the optimal-unitary upper bound $F_{\max}(20)$ on seed~$101$.}
\label{tab:sw_bench}
\resizebox{\textwidth}{!}{%
\begin{tabular}{@{}lcccccc@{}}
\toprule
Method ($N=10$) & \multicolumn{4}{c}{Phase~II ($W=0$): $\Gamma^2/N$ [$F_{\mathrm{dyn}}(20)$]} & \multicolumn{2}{c}{Doorway ($\lambda=0.12$)} \\
\cmidrule(lr){2-5}\cmidrule(lr){6-7}
 & $\lambda=0.12$ & $\lambda=0.25$ & $\lambda=0.40$ & $\lambda=0.60$ & $W=3.5$ & $W=4.5$ ($F_{\max}$) \\
\midrule
Bare $\hat{V}_0$ & $1.44\times 10^{-2}$ [$0.886$] & $6.23\times 10^{-2}$ [$0.069$] & $1.60\times 10^{-1}$ [$0.011$] & $3.59\times 10^{-1}$ [$0.011$] & $1.44\times 10^{-2}$ [$0.319$] & $1.44\times 10^{-2}$ [$0.350$] ($0.931$) \\
Rung SW-1 ($2\mathrm{q}$) & $3.21\times 10^{-3}$ [$0.991$] & $1.33\times 10^{-2}$ [$0.891$] & $3.13\times 10^{-2}$ [$0.634$] & $6.44\times 10^{-2}$ [$0.344$] & $2.32\times 10^{-2}$ [$0.530$] & $4.43\times 10^{-2}$ [$0.123$] \\
Rung exact ($\infty$-ord.) & $3.17\times 10^{-3}$ [$0.991$] & $1.26\times 10^{-2}$ [$0.896$] & $2.82\times 10^{-2}$ [$0.676$] & $5.06\times 10^{-2}$ [$0.603$] & $1.90\times 10^{-2}$ [$0.629$] & $3.29\times 10^{-2}$ [$0.272$] ($0.932$) \\
Coupled $1$-def SW-1 & $7.47\times 10^{-3}$ [$0.952$] & $2.83\times 10^{-2}$ [$0.698$] & $1.08\times 10^{-1}$ [$0.191$] & $3.60\times 10^{-1}$ [$0.007$] & $4.43\times 10^{-2}$ [$0.353$] & $3.79\times 10^{-2}$ [$0.562$] \\
Coupled SW-2 ($\eta=0.5$) & $7.14\times 10^{-4}$ [$0.962$] & $5.16\times 10^{-3}$ [$0.723$] & $3.63\times 10^{-2}$ [$0.328$] & $2.53\times 10^{-1}$ [$0.044$] & $7.78\times 10^{-3}$ [$0.545$] & $5.57\times 10^{-3}$ [$0.738$] ($0.967$) \\
Global SW-1 (exact) & $9.23\times 10^{-3}$ [$0.850$] & $6.40\times 10^{-2}$ [$0.035$] & $1.82\times 10^{-1}$ [$0.048$] & $3.64\times 10^{-1}$ [$0.014$] & $9.51\times 10^{-3}$ [$0.660$] & $1.02\times 10^{-2}$ [$0.401$] \\
Global SW-1 ($\eta=0.5$, ED) & $4.28\times 10^{-4}$ [$0.995$] & $6.45\times 10^{-3}$ [$0.889$] & $4.25\times 10^{-2}$ [$0.302$] & $2.26\times 10^{-1}$ [$0.040$] & $1.23\times 10^{-3}$ [$0.471$] & $1.36\times 10^{-3}$ [$0.633$] \\
\textbf{MPO-Iso ($N_L=4$)} & $6.65\times 10^{-4}$ [$0.992$] & $2.16\times 10^{-3}$ [$0.906$] & $4.23\times 10^{-3}$ [$0.704$] & $6.71\times 10^{-3}$ [$0.610$] & $2.41\times 10^{-3}$ [$0.464$] & $2.64\times 10^{-3}$ [$0.502$] ($0.934$) \\
\textbf{MPO-Iso ($N_L=6$)} & $6.45\times 10^{-4}$ [$0.992$] & $\mathbf{2.02\times 10^{-3}}$ [$\mathbf{0.908}$] & $\mathbf{4.02\times 10^{-3}}$ [$\mathbf{0.707}$] & $\mathbf{6.15\times 10^{-3}}$ [$0.588$] & $2.23\times 10^{-3}$ [$0.459$] & $2.55\times 10^{-3}$ [$0.497$] \\
\bottomrule
\end{tabular}}
\end{table}

\section{Beyond-ED Sparse-Krylov Un-Postselected Local Dynamics and Restricted Equilibrium (\texorpdfstring{$N=8\text{--}20$}{N=8-20})}
\label{sec:S4}

\begin{figure}[htbp]
  \centering
  \includegraphics[width=7.0in]{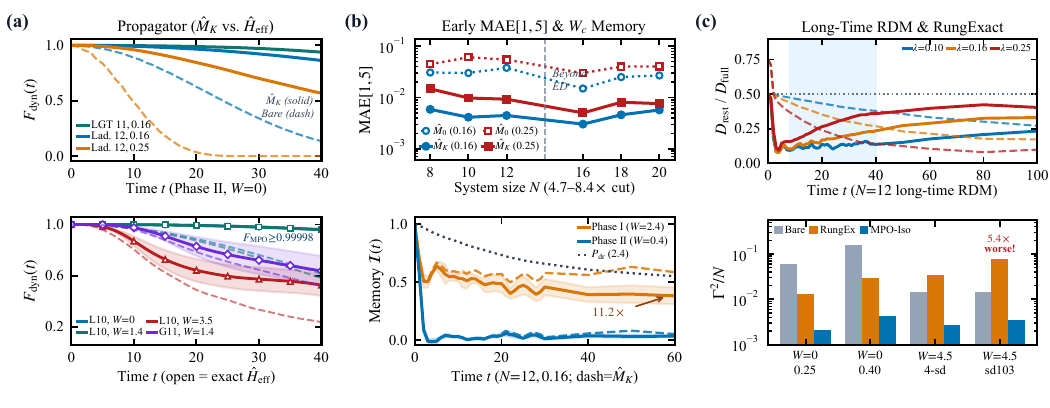}
  \caption{Propagator validation, beyond-ED non-equilibrium MAE, memory, and \texttt{RungExact} boundary. (a) Propagator fidelity $F_{\mathrm{dyn}}^{\mathrm{dr}}(t)$ ($\chi_M=6$, solid) vs.\ exact $F_{\mathrm{proj}}$ (open) and bare (dashed). (b) Top: self-averaging-free early $\mathrm{MAE}[1,5]$ across $N=8\text{--}20$ ($4.7\text{--}8.4\times$ reduction for $N\ge 10$). Bottom: un-postselected memory $\mathcal{I}(t)$ across $W_c$ ($N=12,\lambda=0.16$, $11.2\times$ at $t=60$). (c) Top: $N=12$ long-time RDM distances. Bottom: honest \texttt{RungExact} vs.\ \texttt{MPO-Iso} comparison showing $6.2\text{--}6.8\times$ leakage gain at $W=0$ and catastrophic $5.4\times$ \texttt{RungExact} resonance blowup at $W=4.5$.}
  \label{fig:S3}
\end{figure}

\textbf{Projected propagator validation.}---Defining $A(t)\equiv\hat{V}^\dagger e^{-i\hat{H}t}\hat{V}$ and $U_{\mathrm{eff}}(t)\equiv e^{-i\hat{M}_K t}$, Fig.~\ref{fig:S3}(a) validates both Phase~II ($W=0$, top: ladder $N=12$ sustains $F_{\mathrm{dyn}}^{\mathrm{dr}}(20)=0.966$ at $\lambda=0.16$ and $0.848$ vs.\ $0.035$ bare at $\lambda=0.25$; LGT $N=11$ sustains $0.990$ at $0.16$) and disordered regimes (bottom: $F_{\mathrm{MPO}}\ge 0.99998$ on ladder and $\ge 0.989$ on LGT through $t=40$).

\textbf{Beyond-ED matrix-free sparse-Krylov dynamics ($N=16, 18, 20$).}---To bridge $N\le 12$ full-space ED into the beyond-ED regime without constructing any dense $2^N\times 2^N$ matrix, we assemble the exact real-symmetric sparse CSR Hamiltonian $\hat{H}(\lambda)$ ($\le 31\cdot 2^{20}$ nonzeros at $N=20$, verified to $3.55\times 10^{-15}$ at $N=8$), prepare $\ket{\psi(0)}=\hat{V}\ket{s}/\|\hat{V}\ket{s}\|$ directly by slicing the ITT, evolve $\ket{\psi(t)}=e^{-i\hat{H}t}\ket{\psi(0)}$ via \texttt{scipy.sparse.linalg.expm\_multiply}, contract $P(t)=\|\hat{V}^\dagger\ket{\psi(t)}\|^2$ and $\rho_{m_c}^{\mathrm{rest}}=\Tr_{\setminus m_c}(2^{-K}\hat{V}\hat{V}^\dagger)$ directly from the ITT ($10^{-16}$ exact, Table~\ref{tab:n6_verify}), and compare against exact $2^K$-dimensional evolution under compressed $\hat{M}_K$ and bare $\hat{M}_0$ using identical preparation and bare central-rung readout $\hat{V}^\dagger\tilde{Z}_{m_c}\hat{V}$.

Table~\ref{tab:krylov_n20} compiles the complete size scaling across $N=8, 10, 12$ ($8$ $E\approx 0$ states) and beyond-ED $N=16, 18, 20$ (uniform $4$-state $E\approx 0$ ensembles). Crucially, we report \emph{two} self-averaging-free intensive diagnostics alongside total $\mathrm{MAE}[0,20]$: (i)~the early non-equilibrium window $\mathrm{MAE}[1,5]$ [Fig.~\ref{fig:S3}(b), top], where $\langle\tilde{Z}_{m_c}(t)\rangle$ is still $O(1)$ and $\hat{M}_K$ cuts error $4.7\text{--}8.4\times$ over $\hat{M}_0$ across $N=10\text{--}20$ (whereas late-time $[10,20]$ fluctuations around zero self-average as $O(2^{-K/2})$), and (ii)~the full $4\times 4$ single-rung RDM dynamical trace distance $D_{\mathrm{dyn}}[0,20]=\langle\frac{1}{2}\|\rho_{m_c}(t)-\rho_{m_c}^{\mathrm{eff}}(t)\|_1\rangle$, which remains strictly $N$-independent at $0.067\text{--}0.079$ ($\lambda=0.16$) and $0.137\text{--}0.148$ ($\lambda=0.25$) across a $4096\times$ increase in Hilbert-space dimension ($2^8\to 2^{20}$) even as matched $E\approx 0$ global retention $P_{E\approx 0}(20)$ collapses from $0.669\to 0.277$. Over the unified window $[8,20]$, $D_{\mathrm{rest}}$ sharpens monotonically with size ($0.234\to 0.093$ at $\lambda=0.16$) while $D_{\mathrm{full}}$ locks near $0.39\text{--}0.43$. Figure~\ref{fig:S3}(b) (bottom) confirms $11.2\times$ un-postselected magnetization memory contrast across $W_c$ at $t=60$ ($N=12, \lambda=0.16$), and Fig.~\ref{fig:S3}(c) (top) shows long-time ($t\le 100$) RDM escape at $N=12$ (at $\lambda=0.25$, fast defect escape compresses the plateau to an early dip $0.093$).

\begin{table}[htbp]
\centering
\caption{Apples-to-apples un-postselected local dynamics across $N=8\text{--}12$ (ED, $8$ $E\approx 0$ states) and beyond-ED $N=16,18,20$ (sparse Krylov, uniform $4$-state $E\approx 0$ ensembles, $\chi_V=16$). All $P_{E\approx 0}(20)$ values are matched to the same $E\approx 0$ initial-state ensembles; RDM distances use the unified $[8,20]$ window.}
\label{tab:krylov_n20}
\resizebox{\textwidth}{!}{%
\begin{tabular}{@{}cccccccccc@{}}
\toprule
$N$ ($2^N$) & States & $\lambda$ & $P_{E\approx 0}(20)$ & $n_{\mathrm{def}}(20)$ & $D_{\mathrm{dyn}}[0,20]$ & $\mathrm{MAE}[1,5]$ ($\hat{M}_K$/$\hat{M}_0$) & $\mathrm{MAE}[0,20]$ ($\hat{M}_K$/$\hat{M}_0$) & $D_{\mathrm{rest}}[8,20]$ & $D_{\mathrm{full}}[8,20]$ \\
\midrule
$16$ ($6.6\times 10^4$) & $4$ & $0.10$ & $0.821$ & $0.053$ & $0.032$ & $0.0020$ / $0.0159$ ($8.0\times$) & $0.0046$ / $0.0169$ & $0.067$ & $0.456$ \\
\midrule
$8$ ($256$)             & $8$ & $0.16$ & $0.825$ & $0.119$ & $0.074$ & $0.0059$ / $0.0308$ ($5.2\times$) & $0.0321$ / $0.0637$ & $0.234$ & $0.428$ \\
$10$ ($1024$)           & $8$ & $0.16$ & $0.776$ & $0.123$ & $0.073$ & $0.0041$ / $0.0301$ ($7.3\times$) & $0.0194$ / $0.0448$ & $0.175$ & $0.406$ \\
$12$ ($4096$)           & $8$ & $0.16$ & $0.679$ & $0.121$ & $0.079$ & $0.0045$ / $0.0379$ ($8.4\times$) & $0.0234$ / $0.0412$ & $0.137$ & $0.394$ \\
$16$ ($6.6\times 10^4$) & $4$ & $0.16$ & $0.627$ & $0.116$ & $0.070$ & $0.0030$ / $0.0150$ ($5.0\times$) & $0.0109$ / $0.0204$ & $0.106$ & $0.404$ \\
$18$ ($2.6\times 10^5$) & $4$ & $0.16$ & $0.554$ & $0.127$ & $0.070$ & $0.0046$ / $0.0250$ ($5.4\times$) & $0.0097$ / $0.0162$ & $0.099$ & $0.402$ \\
$20$ ($1.0\times 10^6$) & $4$ & $0.16$ & $0.552$ & $0.119$ & $\mathbf{0.067}$ & $0.0057$ / $0.0269$ ($4.7\times$) & $0.0072$ / $0.0162$ & $\mathbf{0.093}$ & $0.408$ \\
\midrule
$8$ ($256$)             & $8$ & $0.25$ & $0.669$ & $0.223$ & $0.137$ & $0.0148$ / $0.0445$ ($3.0\times$) & $0.0615$ / $0.1151$ & $0.239$ & $0.347$ \\
$10$ ($1024$)           & $8$ & $0.25$ & $0.600$ & $0.227$ & $0.141$ & $0.0098$ / $0.0611$ ($6.2\times$) & $0.0450$ / $0.0772$ & $0.216$ & $0.317$ \\
$12$ ($4096$)           & $8$ & $0.25$ & $0.461$ & $0.226$ & $0.148$ & $0.0093$ / $0.0547$ ($5.9\times$) & $0.0397$ / $0.0628$ & $0.207$ & $0.299$ \\
$16$ ($6.6\times 10^4$) & $4$ & $0.25$ & $0.353$ & $0.226$ & $0.139$ & $0.0050$ / $0.0299$ ($6.0\times$) & $0.0199$ / $0.0283$ & $0.192$ & $0.307$ \\
$18$ ($2.6\times 10^5$) & $4$ & $0.25$ & $0.300$ & $0.229$ & $0.138$ & $0.0081$ / $0.0400$ ($4.9\times$) & $0.0163$ / $0.0324$ & $0.192$ & $0.308$ \\
$20$ ($1.0\times 10^6$) & $4$ & $0.25$ & $\mathbf{0.277}$ & $\mathbf{0.226}$ & $\mathbf{0.138}$ & $0.0076$ / $0.0405$ ($5.3\times$) & $0.0135$ / $0.0226$ & $0.186$ & $0.313$ \\
\bottomrule
\end{tabular}}
\end{table}

\section{Non-Factorizable 1D \texorpdfstring{$\mathbb{Z}_2$}{Z2} LGT (\texorpdfstring{$N=31$}{N=31}), Two-Scale Audits, and \texorpdfstring{$D_\Pi=2$}{DPi=2} Doorway Microscope}
\label{sec:S5}

\textbf{Canonical $1\mathrm{D}$ $\mathbb{Z}_2$ LGT and beyond-ED $N=15$ local dynamics.}---On $N=2K+1$ qubits---matter spins $\sigma_{2m}$ ($m=0,\dots,K$) and gauge links $\tau_{2j+1}$ ($j=0,\dots,K-1$) with Gauss generators $G_m=\tau_{2m-1}^z\sigma_{2m}^z\tau_{2m+1}^z$ ($\tau_{-1}^z=\tau_{2K+1}^z=+1$)---the Hamiltonian reads
\begin{align}
  \hat{H}_{\mathrm{LGT}}(\lambda) &= \sum_{m=0}^{K} c_m\!\left(\hat{I} - G_m\right)
  - \sum_{j=0}^{K-1}\!\left(J_x \sigma_{2j}^x \tau_{2j+1}^x \sigma_{2j+2}^x + J_y \sigma_{2j}^y \tau_{2j+1}^x \sigma_{2j+2}^y\right)
  + U\sum_{j=0}^{K-1} \sigma_{2j}^z \sigma_{2j+2}^z \nonumber\\
  &\quad + \sum_{m=0}^{K} \mu_m \sigma_{2m}^z - \sum_{j=0}^{K-1} h_j \tau_{2j+1}^z
  + \lambda\!\left(\sum_{m=0}^{K} g_m^{\mathrm{mat}} \sigma_{2m}^x + \sum_{j=0}^{K-1} g_j^{\mathrm{link}} \tau_{2j+1}^x\right),
  \label{eq:z2_lgt}
\end{align}
with $J_x=0.65, J_y=0.25, U=0.35$, $\mu_m=0.45+0.07\cos(2\pi\varphi m)$, $h_j=0.40+0.17\delta_{j,0}+w_j$, $g_m^{\mathrm{mat}}=1+0.12\cos(2\pi\varphi m)$, $g_j^{\mathrm{link}}=0.7[1+0.12\sin(2\pi\varphi j)]$, and $c_{2r}=+v_1, c_{2r+1}=-v_2$ (default $v_1=3.8, v_2=2.1$). Equation~\eqref{eq:z2_lgt} has an exact $D_H=6$ MPO and a non-factorizable $\chi_V(\hat{V}_0)=2$ Gauss-law encoding ($n_{2m}=s_{m-1}\oplus s_m$), so no single-rung decoupling exists. Unlike the ladder's $E=0$ GOE sea, $\Tr(\hat{H}_{\mathrm{LGT}})/2^N=\sum_m c_m > 0$ and $\mathcal{H}_{\mathrm{phys}}^\perp$ splits into Gauss blocks ($\langle r\rangle_{\mathrm{full}}=0.391$ at $N=11$), while $\{G_m=+1\}$ itself obeys a half-Page volume law ($\langle S\rangle_{\mathrm{phys}}=1.297$ vs.\ $S_{\mathrm{Page}}(5)=1.136$ at $N=11, W=0$).

\begin{figure}[htbp]
  \centering
  \includegraphics[width=7.0in]{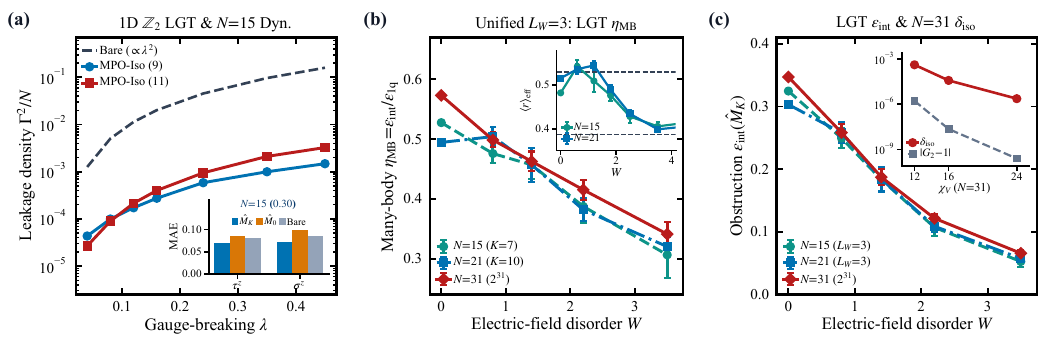}
  \caption{Canonical $1\mathrm{D}$ $\mathbb{Z}_2$ LGT benchmark [Eq.~\eqref{eq:z2_lgt}] under unified $L_W=3, \chi_W=10$. (a) Leakage suppression ($N=9,11$); inset: beyond-ED $N=15$ ($W=1.4, \lambda=0.30$) un-postselected gauge-link and matter-spin MAE$[0,20]$. (b) Genuine many-body ratio $\eta_{\mathrm{MB}}$ ($N=15,21,31$) with $N=15,21$ $\langle r\rangle_{\mathrm{eff}}$ inset. (c) ED-free $\epsilon_{\mathrm{int}}(\hat{M}_K)$ ($N=15,21,31$) with $N=31$ exact $4$-copy $\delta_{\mathrm{iso}}$ convergence inset ($\to 2.3\times 10^{-6}$ at $\chi_V=24$).}
  \label{fig:S4}
\end{figure}

Table~\ref{tab:z2_lgt} and Fig.~\ref{fig:S4} report the unified $L_W=3, \chi_W=10$ protocol across $N=15, 21, 31$ alongside exact $4$-copy $\delta_{\mathrm{iso}}$ certification ($\delta_{\mathrm{iso}}=4.08\times 10^{-4}\to 3.74\times 10^{-5}\to 2.32\times 10^{-6}$ at $N=31$ for $\chi_V=12, 16, 24$; $\eta_{\mathrm{MB}}$ drops $0.573\to 0.341$ and $\epsilon_{\mathrm{int}}$ drops $0.347\to 0.066$). Testing un-postselected local dynamics via sparse Krylov over $4$ $E\approx 0$ logical states on the non-factorizable gauge model [Fig.~\ref{fig:S4}(a), inset] confirms that in the disordered strong-coupling regime ($W=1.4, \lambda=0.30$), $\hat{M}_K$ beats both same-prep $\hat{M}_0$ and bare on \emph{both} central gauge link $\tau_{2j_c+1}^z$ and matter spin $\sigma_{2j_c}^z$: at $N=11$ ($P_{\mathrm{dr}}(20)=0.768$ vs.\ bare $0.641$), matter MAE drops $36\%$ ($0.0480$ vs.\ $\hat{M}_0$ $0.0633$, bare $0.0754$) and link MAE drops $28\%$ ($0.0824$ vs.\ bare $0.1145$); at beyond-ED $N=15$ ($2^{15}$, $P_{\mathrm{dr}}(20)=0.424$ vs.\ bare $0.325$), $\hat{M}_K$ achieves $0.0708$ (link) and $0.0721$ (matter) vs.\ $\hat{M}_0$ $0.0854 / 0.0988$ and bare $0.0817 / 0.0850$ (at weak $W=0,\lambda=0.16$ where $P_{\mathrm{bare}}(20)=0.886$, both dressed and bare MAEs are small, $\approx 0.018$).

\begin{table}[htbp]
\centering
\caption{Canonical $1\mathrm{D}$ $\mathbb{Z}_2$ LGT exactness ($N=7,9$) and unified $L_W=3$ convergence at $N=31$ ($K=15, W=0, \lambda=0.16, N_L=4$) with exact $4$-copy $\delta_{\mathrm{iso}}$.}
\label{tab:z2_lgt}
\resizebox{\textwidth}{!}{%
\begin{tabular}{@{}lcccccc@{}}
\toprule
Audit ($1\mathrm{D}$ $\mathbb{Z}_2$ LGT) & $\RMPO/N$ (or error) & Supp. & Exact $\delta_{\mathrm{iso}}$ & $|G_2-1|$ & $\epsilon_{\mathrm{int}}$ ($L_W=3$) & $\eta_{\mathrm{MB}}$ \\
\midrule
$N=7,9$ $\|\hat{H}_{\mathrm{MPO}}-\hat{H}_{\mathrm{dense}}\|_F$ & $1.62\times 10^{-14}$ / $5.72\times 10^{-14}$ & --- & $0.0$ & $0.0$ & --- & --- \\
$N=31$, $\chi_V=12$ & $7.374\times 10^{-4}$ & $26.3\times$ & $4.08\times 10^{-4}$ & $1.67\times 10^{-6}$  & $0.341$ & $0.555$ \\
$N=31$, $\chi_V=16$ & $6.309\times 10^{-4}$ & $30.7\times$ & $3.74\times 10^{-5}$ & $2.26\times 10^{-8}$  & $0.347$ & $0.573$ \\
$N=31$, $\chi_V=24$ & $8.046\times 10^{-4}$ & $24.1\times$ & $\mathbf{2.32\times 10^{-6}}$ & $2.51\times 10^{-10}$ & $0.351$ & $0.573$ \\
\bottomrule
\end{tabular}}
\end{table}

\begin{figure}[htbp]
  \centering
  \includegraphics[width=7.0in]{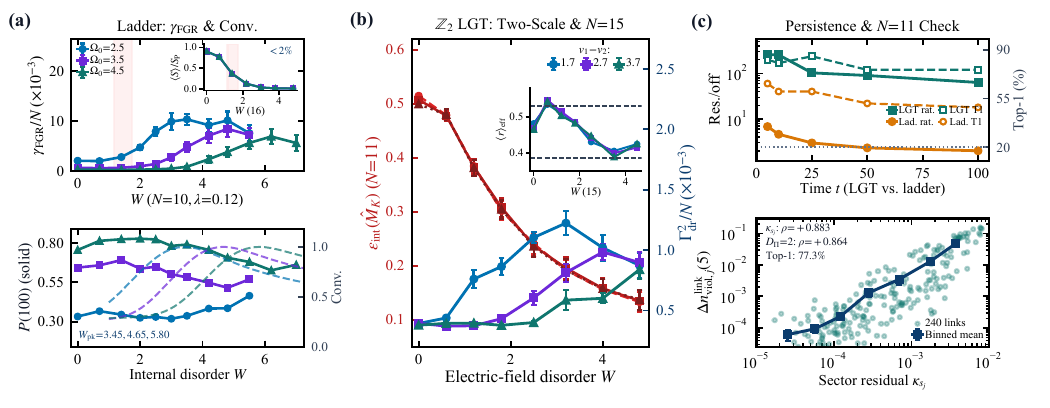}
  \caption{Two-scale control, out-of-sample peak convolution, and $N=11$ dynamical validation of the doorway microscope. (a) Ladder $\gamma_{\mathrm{FGR}}/N$ shift ($N=16$ $<2\%$ lock inset) and matched-seed $P(100)$ troughs vs.\ out-of-sample convolution curves. (b) $\mathbb{Z}_2$ LGT two-scale lock ($N=11$ and $N=15$ $\langle r\rangle_{\mathrm{eff}}$ inset). (c) Top: pinned LGT vs.\ mobile ladder doorway persistence ($t=5\text{--}100$). Bottom: $N=11$ dynamical validation linking compressed residuals ($\kappa_{s_j}$ and $D_\Pi=2$ $\tilde{\kappa}_{s_j}$) directly to real-time Gauss-violation growth $\Delta n_{\mathrm{viol},j}^{\mathrm{link}}$.}
  \label{fig:S5}
\end{figure}

\textbf{Two-scale control and exact $D_\Pi=2$ parity-check MPO doorway microscope.}---Figure~\ref{fig:S5}(a)–(b) documents two-scale invariance across both models ($<2\%$ $W_c$ lock at $N=16$, matched-seed $P(100)$ troughs and zero-parameter empirical convolution predicting $W_{\mathrm{peak}}=3.45,4.65,5.80$ vs.\ $3.5,4.8,6.2$). To compute exclusive single-link doorway residuals $\tilde{\kappa}_{s_j}\equiv 2^{-K}\|\hat{\Pi}_{s_j}(\hat{H}\hat{V}-\hat{V}\hat{M}_K)\|_F^2$ completely without diagonalization at arbitrary $N=2K+1$, we represent any Gauss-sector projector $\hat{\Pi}_{\vec{\gamma}}=\prod_{m=0}^K [\hat{I}+(-1)^{\gamma_m}G_m]/2$ ($\gamma_m\in\{0,1\}$) as an exact diagonal MPO of bond dimension $D_\Pi=2$ carrying a single binary parity state $c\in\{0,1\}$:
\begin{equation}
  \Pi^{[0]}_{0,p,p\oplus\gamma_0}=1, \qquad
  \Pi^{[2j+1]}_{p,p,p}=1, \qquad
  \Pi^{[2m]}_{c,p,c\oplus p\oplus\gamma_m}=1\ (1\le m<K), \qquad
  \Pi^{[2K]}_{c,p,0}=\delta_{c\oplus p,\gamma_K}.
  \label{eq:S_dpi2}
\end{equation}
Because every single-link violation sector $s_j$ ($\gamma_j=\gamma_{j+1}=1$, all other $\gamma_m=0$) differs from the physical projector $\hat{\Pi}_{\mathrm{phys}}$ ($\vec{\gamma}=\vec{0}$) only at the two matter sites $2j$ and $2j+2$, caching left/right environments of $\hat{\Pi}_{\mathrm{phys}}$ for the three terms $A_1=2^{-K}\Tr(\hat{V}^\dagger\hat{H}^\dagger\hat{\Pi}\hat{H}\hat{V})$, $A_2=2^{-K}\Tr(\hat{M}_K^\dagger\hat{V}^\dagger\hat{\Pi}\hat{V}\hat{M}_K)$, and $A_3=2^{-K}\mathrm{Re}\,\Tr(\hat{V}^\dagger\hat{H}^\dagger\hat{\Pi}\hat{V}\hat{M}_K)$ extracts all $K$ link residuals $\tilde{\kappa}_{s_j}=A_1+A_2-2A_3$ in a single $O(N\chi_V^3 D_H^2)$ sweep (verified to $2.33\times 10^{-15}$ against dense matrices at $N=9$, Table~\ref{tab:n6_verify}). Note that $\tilde{\kappa}_{s_j}$ replaces exact $\hat{H}_{\mathrm{eff}}$ in the dense $N=11$ diagnostic $\kappa_{s_j}=2^{-K}\|\hat{\Pi}_{s_j}\hat{Q}\hat{H}\hat{V}\|_F^2$ by compressed $\hat{M}_K$ (differing only by the negligible local truncation $\hat{\Pi}_{s_j}\hat{V}(\Heff-\hat{M}_K)$).

At $N=11$ ($24$ chains / $120$ links, $W=4.0, \lambda=0.16$), ED-free $\tilde{\kappa}_{s_j}$ predicts real-time Gauss-violation growth $\Delta n_{\mathrm{viol},j}^{\mathrm{link}}(t=25)$ with Spearman $\rho=+0.864$ and $17/22\,(77.3\%)$ Top-$1$ accuracy, matching dense $64$-sector $\kappa_{s_j}$ ($\rho=+0.883$ at $t=5$, $75.0\%$ Top-$1$ over $48$ chains; bare $|\rho|<0.02$) [Fig.~\ref{fig:S5}(c)]. Deployed completely ED-free at $N=31$ ($K=15$ links, $2^{31}\approx 2.15\times 10^9$ Hilbert space, $8$ seeds $\times 3$ gaps $=24$ chains / $360$ links, mean sweep time $0.42\,\mathrm{s}$/chain, $\max\delta_{\mathrm{iso}}=6.91\times 10^{-5}$), $\tilde{\kappa}_{s_j}$ resolves $\delta_j^{\mathrm{LGT}}$ with $\rho=-0.816$ (vs.\ bare $-0.064$), $16.56\times$ resonant ($\delta_j<0.35$) to off-resonant ($\delta_j>1.0$) median contrast, and $16/24\,(66.7\%)$ Top-$1$ ($18/24 = 75.0\%$ Top-$2$) accuracy out of $15$ links (random $6.7\%$). Inspecting the $8/24$ Top-$1$ misses shows $7/8$ occur when two links are nearly degenerate in detuning ($\delta_{\text{2nd}}\in[0.065,0.253]$), where true multi-body dressed amplitudes reflect competing resonances rather than bare single-link detuning alone. On fixed chains \texttt{seed=108} and \texttt{seed=105}, tuning $v_1-v_2=1.7\to 2.7\to 3.7$ steers $\arg\max_j\tilde{\kappa}_{s_j}$ $3/3$ across links $4\to 2\to 7$ [Fig.~3(c), inset] and $0\to 2\to 6$.

\end{document}